\documentclass{article}
\usepackage{graphicx} 
\usepackage{amsmath}
\usepackage{physics}
\usepackage{url}
\usepackage{hyperref}
\usepackage{xurl}
\usepackage{float}
\usepackage[skins]{tcolorbox}
\usepackage{tikz}
\usepackage{subcaption}
\usepackage{calc} 
\usepackage{authblk}

\title{ Programming Spatial Entanglement: A Compressed Distance for Fluctuation-Sensitive Discrimination}
\author[1,2]{Michail Katidis}
\author[1,2]{Santosh Kumar}
\author[1,2,*]{Yuping Huang}
\affil[1]{Department of Physics, Stevens Institute of Technology, Hoboken, New Jersey 07030, USA}
\affil[2]{Centre for Quantum Science and Engineering, Stevens Institute of Technology, Hoboken, New Jersey 07030, USA}
\affil[*]{\texttt{yhuang5@stevens.edu}}

\begin{document}

\maketitle
\begin{abstract}
Spatial entanglement provides a valuable resource for accessing high dimensional quantum correlations, with potential applications in quantum information processing and computing. Here, we experimentally demonstrate a measurement scheme for estimating  the distance between different patterns, using  the spatial correlations of spontaneous parametric down-conversion (SPDC) biphotons. We define a heuristic distance between randomly rotated Hermite--Gaussian mode bases, which is calculated by experimentally measuring the coincidence to accidental ratio and is consistent with the theoretical distance calculation. The protocol 
is sensitive to small fluctuations of the projected modes, and compresses the measured information into a compact distance metric without any filtering or correction. We further show that the distortion of the compressed distance follows the Johnson--Lindenstrauss scaling and reaches the experimental noise floor at $K_{\min} \approx 20$ projections. The distance information can act as a building block of a kernel function with the projection matrix playing the role of the learned feature map, which opens a pathway to quantum enhanced machine learning algorithms. 
\end{abstract}

\section{Introduction}
The fields of  quantum information and quantum computing often intersect but address fundamentally different questions. Quantum information is concerned with how quantum states are represented, transmitted, and measured, and it is used in encoding, communication, cryptography, and metrology schemes. It treats entanglement as a property to be characterized and exploited for tasks such as secure key distribution, teleportation, and enhanced sensing \cite{nielsen2000quantum,horodecki2009quantum}. Quantum computing, on the other hand, asks how quantum states can be manipulated to perform computational tasks that are intractable classically, and  treats entanglement as a computational resource—something utilized by gates and algorithms to produce a speedup \cite{di2008quantum,preskill2018quantum}. In the vast majority of quantum-information work, entanglement is used passively as a single component in a setup composed mostly of classical gates. The entangled state is generated, distributed, and detected, but is never "programmed" to perform a computation beyond the narrow  information-theoretic task for which it was prepared \cite{pan2020multiphoton,walborn2010spatial}.

Photon entanglement in multiple spatial modes has been extensively studied, starting  with the experimental observation of the conservation of orbital angular momentum \cite{mair2001entanglement} and the realization of the Einstein, Podolksy, Rosen (EPR) paradox using position-momentum entanglement of photons \cite{howell2004realization,o2005pixel}. In recent years, the development of spatial light modulators (SLM) has led to exciting new discoveries \cite{rosales2017shape}. SLMs are capable of continuously modulating  each spatial mode/pixel, which opens  the road for certifying high dimensional entanglement in different bases \cite{bavaresco2018measurements,giovannini2013characterization,valencia2020high}, fully characterizing  position-momentum degrees of freedom \cite{srivastav2022characterizing} and calculating the spiral bandwidth of entangled biphotons \cite{kopf2025conservation,law2004analysis,miatto2011full,torres2003quantum,valencia2021entangled,yao2011angular}.
Many applications have emerged, such as
reconstructing the quantum correlations of entangled photons that propagate through scattering media \cite{courme2025non,valencia2020unscrambling,verniere2026entanglement}, state preparation for multidimensional quantum key distribution \cite{torres2003preparation}, multidimensional optical encryption  \cite{petrini2026degree}
 and 
building entanglement based neural networks for  classification tasks
\cite{bowie2024quantum,cai2015entanglement,minati2026quantum,roncallo2025quantum,roncallo2026quantum}.

Multi-pixel and multi-photon correlations between quantum images \cite{massar2023multiphoton,walborn2004brothers,walborn2010spatial} have been proven to enhance imaging and sensing \cite{cameron2024shaping,cameron2024tutorial,meda2017photon}, with applications such as pattern recognition \cite{banchi2020quantum,moodley2023time,ortolano2023quantum} and phase retrieval \cite{ortolano2021phase}. Quantum entanglement provides non-local correlations between pixels that  can achieve a larger signal to
noise ratio compared to classical imaging methods \cite{brida2011experimental}.
The process of extracting  the maximum information per pixel and utilizing it to
distinguish between different quantum channels is called quantum reading. 
It has been shown that, for a low number of photons, the probability of error in discriminating two arbitrary states is always lower for an entangled source than for a coherent source \cite{banchi2020quantum,ortolano2021experimental,pirandola2011quantum}. Assigning a distance between two quantum states is a way of quantifying their distinguishability and can provide information on the probability of error in discriminating between them
\cite{audenaert2007discriminating,braunstein1994statistical,fuchs1999cryptographic}.

In this work, we experimentally investigate the use of spatially entangled SPDC biphotons for estimating distances between structured spatial patterns. Rather than reconstructing the complete spatial distribution or relying exclusively on direct mode-overlap measurements, we exploit the joint spatial correlations of the signal and idler photons to construct an experimentally accessible heuristic distance measurement. Specifically, we consider randomly rotated Hermite–Gaussian (HG) mode bases and evaluate their distinguishability through coincidence-to-accidental ratios (CARs). By performing a finite number of measurements $K \leq 100$, using randomly selected spatial modes, we project the high-dimensional spatial information onto a lower-dimensional measurement space. The distance is then estimated directly from these projections, substantially reducing the amount of information required for subsequent processing.
We experimentally demonstrate that the resulting distance measure is consistent with theoretical predictions and is sensitive to small variations in the projected spatial modes. 

To quantify how many projections are actually needed, we compare the distance estimated from $K$ projections to the theoretical distance computed from the full spatial profiles, using the relative Frobenius error after an optimal global rescaling, and average over independent random subsets of projections. The resulting distortion follows the Johnson--Lindenstrauss scaling and reaches the experimental noise floor at $K_{\min} \approx 20$ projections. This shows that the relevant distance information is already contained in a small, randomly chosen subset of the measurements, without any post-processing 
of the measured data. This connects to the principle underlying machine-learning approaches to pattern recognition, where the model is trained on raw measurements and learns the discriminating information between patterns directly, without an explicit filtering step. The projection-based estimator plays the same role here, with the projection matrix acting as the learned feature map.


This measurement strategy provides a route toward efficient discrimination of structured spatial patterns using quantum correlations. In particular, the resulting distance measure can serve as a building block for constructing kernel functions for quantum machine learning, where pairwise similarities between input patterns are used for classification and other learning tasks. In addition, by employing SLMs in both photon arms, we access the joint transverse-momentum amplitude of the biphoton state, providing complementary information about its spatial correlations and high-dimensional entanglement. Together, these results demonstrate how spatially entangled photons can be utilized not only for characterizing quantum correlations but also for extracting compact, experimentally useful information for pattern discrimination and quantum information processing.



\section{Theoretical model}

\subsection{State preparation}

We generate spatially entangled photon pairs through the process of SPDC in a nonlinear crystal. A pump laser operating at a wavelength of $\lambda_p = 775.87 \text{ nm}$ is incident on the crystal \cite{gayer2008temperature,ppln}.
In SPDC, a pump photon can be converted into a pair of lower-energy photons, conventionally referred to as the signal and idler photons.
The Hamiltonian responsible for this phenomenon has a linear and a nonlinear part \cite{schneeloch2016introduction,schneeloch2019introduction,helt2012does,kulkarni2022classical,kumar2021spatiotemporal,yang2008spontaneous}, for details see Appendix \ref{SPDC equations}. 
The way SPDC works is that one pump (p) photon $\ket{1}_p\ket{0}_s\ket{0}_i$ is converted into a signal (s) and idler (i)  biphoton $\ket{0}_p\ket{1}_s\ket{1}_i$, but the inverse process can also occur.
Also note that energy conservation tells us that 
$
    \hbar \omega_p = \hbar \omega_s + \hbar \omega_i
$. 
Since the pump wavelength is fixed at $\lambda_p$, the twin photons consist of all pairs of wavelengths $(\lambda_s,\lambda_i)$ that satisfy 
$
    \frac{1}{\lambda_p} = \frac{1}{\lambda_s} + \frac{1}{\lambda_i}
$.
In addition to energy, the process must also conserve transverse momentum. Because the crystal is periodically poled, the quasi-phase-matching condition reads
$ \vec{k}_p = \vec{k}_s + \vec{k}_i + \vec{K},
    $
where $\vec{k}_p$, $\vec{k}_s$, and $\vec{k}_i$ are the wavevectors of the pump, signal, and idler, and $\vec{K}$ is the grating vector of the poling structure \cite{fejer1992quasi,mizuuchi2002broadening}. In the collinear case \cite{baghdasaryan2021justifying} the three wavevectors are parallel, so that momentum conservation reduces to a scalar condition on the longitudinal components \cite{schneeloch2016introduction,monken1998transfer}, and the transverse momenta of the signal and idler are equal and opposite about the pump axis ($k_s = -k_i$) \cite{walborn2010spatial}. In the collinear case, the SPDC state at the crystal plane is \cite{baghdasaryan2021justifying,law2004analysis,monken1998transfer,saleh2000duality,srivastav2022characterizing, torres2003preparation,yao2011angular}
    \begin{equation}
        \ket{\Psi_{SPDC}} = C \int d^2r_{\perp} {\Psi}(\vec{r}_{\perp})\hat{a}^{\dagger}_s(\vec{r}_{\perp})\hat{a}^{\dagger}_i(\vec{r}_{\perp}) \ket{0}_s\ket{0}_i,
    \end{equation}
where C is a normalization factor, $\Psi(\vec{r}_{\perp})$ is the spatial mode profile of the pump, $\ket{0}_s\ket{0}_i$ is the vacuum state, and $\vec{r}_{\perp} \equiv(x,y)$.

\subsection{Measurement operators }

To determine the measurement operators for the signal and idler photons at the crystal plane, we back-propagate the detected fiber mode through the optical system. Specifically, the mode is first propagated from the fiber plane to the SLM plane through a 4-f imaging system with the appropriate magnification, and subsequently from the SLM plane to the crystal plane through a 2-f optical system, which implements an inverse Fourier transform.
     A fiber-coupled (or SLM-filtered) detector measures the photon in a specific spatial mode. 
     
     For $\tau = \text{signal(s) or idler(i)} $, the standard mode-operator $\hat{m}_{\tau}$ annihilates a photon whose transverse wavefunction is  ${m}_{\tau}(\vec{r}_\perp)$ (see eq. \ref{mhat}, \ref{m} ).
The POVM operator for each arm $\tau$ is 
$\hat{\Pi}_{\tau} =  \hat{m}_{\tau} ^{\dagger} \hat{m}_{\tau}$,
    which is the photon number operator in mode ${m}_{\tau}$.
For coincidence measurement we need the Joint POVM operator. The joint detection of one signal photon in mode $m_s$
  and one idler photon in mode $m_i$
  corresponds to the normally-ordered joint operator 
$\hat{\Pi}_{si} =  \hat{m}_{s} ^{\dagger} \hat{m}_{i} ^{\dagger} \hat{m}_{s} \hat{m}_{i}$.
 The expressions of the signal/idler counts probability and of the coincidence counts probability  can be found 
in Appendix \ref{POVM measurements}.

\subsection{Heuristic distance of rotated modes}
We begin with the Hermite–Gaussian (HG) modes, ($\mathrm{HG}_{m,n}$)\cite{walborn2005conservation,walborn2012generalized}, characterized by their transverse mode indices $m,n$. We select a subset of (N=3) orthonormal modes as our basis:
        $B_1(\vec{r}_{\perp}) = \mathrm{HG}_{00}(\vec{r}_{\perp})$, $
        B_2(\vec{r}_{\perp}) = \mathrm{HG}_{01}(\vec{r}_{\perp}),$ and $
        B_3(\vec{r}_{\perp}) = \mathrm{HG}_{02}(\vec{r}_{\perp})$.
    There are $
    \binom{N}{2} = \frac{N(N-1)}{2}$ distinct pairs of modes that can be mixed through pairwise rotations. The rotation in the $(i,j)$- plane by an anlge $\theta$ can be described by the $N \times N$ matrix,
    \begin{equation}
        G_{i,j}(\theta) = \begin{bmatrix}
    I_{i-1} & \textbf{0}_{i-1,1} & \textbf{0}_{i-1,j-i-1} & \textbf{0}_{i-1,1} &   \textbf{0}_{i-1,N-j} \\
    \textbf{0}_{1,i-1} & \cos\theta & \textbf{0}_{1,j-i-1}  &   -\sin \theta &  \textbf{0}_{1,N-j} \\
    \textbf{0}_{j-i-1,i-1} & \textbf{0}_{j-i-1,1} & I_{j-i-1} & \textbf{0}_{j-i-1,1} &  \textbf{0}_{j-i-1,N-j}\\
    \textbf{0}_{1,i-1} & \sin \theta & \textbf{0}_{1,j-i-1} & \cos \theta &  \textbf{0}_{1,N-j}  \\
    \textbf{0}_{N-j,i-1} & \textbf{0}_{N-j,1} & \textbf{0}_{N-j,j-i-1} & \textbf{0}_{N-j,1} & I_{N-j}
\end{bmatrix}.
    \end{equation}
   Any rotation (any element of $SO(N)$) can be generated by consecutive $2D$ rotations.
       \begin{equation}
           R(\vec{\theta}) = \prod_{t=1}^{\binom{N}{2}} G_{i_t,j_t}(\theta_t),
       \end{equation}
where $\vec{\theta}  = (\theta_t)_{t=1,...,\binom{N}{2}}$ and $ \big\{(i_t,j_t): t=1,..., \binom{N}{2}\big\} = \big\{ (i,j): i \leq j\big\}$. Now we sample $K=100$ random angle vectors $\vec{\theta}^{(k)}, k=1,...,K$, which creates K randomly rotated sets of basis.
       If we fix $k \in \{1,...,K\}$ then 
       \begin{equation}
           \Phi_k^{(n)}(\vec{r}_{\perp}) = \sum_{j=1}^N \Big[R\big(\vec{\theta}^{(k)}\big)\Big]_{nj} B_{j}(\vec{r}_{\perp}), \hspace{3mm } 
       \end{equation}
  is a basis, where $n=1,...,N$. We choose $n=1$ for the signal arm and $n=2$ for the idler. In addition, we select $ k_1 =40, k_2 =37 $ from the $K=100$ random rotated basis. These two modes are chosen because
their transverse structure is concentrated near the center of the signal and idler beams, so that most of the mode structure is captured  by the collection optics rather than being lost. For other choices of $k$, the higher-order spatial structure extends further from the beam center and is therefore only partially collected, which would distort the measured coincidence profiles and make the measurements less reliable. 

  The theoretical distance between two signal patterns is given by
    \begin{equation}
        dist\left(\Phi_{k}^{(1)} ,\Phi_{l}^{(1)} \right) = \int 
        \left | \Phi^{(1)}_{k}(\vec{r}_{\perp})- \Phi^{(1)}_{l}(\vec{r}_{\perp}) \right| d^2 {r}_{\perp},
    \end{equation}
    To calculate the distance experimentally we start by scanning all the rotated samples $\Phi^{(2)}_m(\vec{r}_{\perp})$ in the idler arm and then measure the Coincidence Counts 
    \begin{equation}
        CC(k,m) = \bra{\Psi_{SPDC}} \hat{\Pi}_{si}\left(\Phi_{k}^{(1)},\Phi_{m}^{(2)} \right)\ket{\Psi_{SPDC}}, 
    \end{equation}
    and the Signal and Idler Counts
    \begin{equation}
        SC(k) = \bra{\Psi_{SPDC}} \hat{\Pi}_s\left(\Phi_{k}^{(1)}\right) \ket{\Psi_{SPDC}},
    \end{equation}
    \begin{equation}
        IC(m) =  \bra{\Psi_{SPDC}} \hat{\Pi}_i\left(\Phi_{m}^{(2)}\right) \ket{\Psi_{SPDC}},
    \end{equation}
The mode normalized Coincidence to Accidental Ratio $(\widetilde{CAR})$ is 
\begin{equation}
    \widetilde{CAR}(k,m) = \frac{CC(k,m)}{\sqrt{SC(k) IC(m)}}.
\end{equation}
We choose this normalization because we want to have $\widetilde{CAR}$ independent of pump power fluctuations.  The coincidence counts scale linearly with the pump power, while the signal and idler counts also scale linearly. As a result, the $CAR$ defined in Appendix \ref{CARappendix} is inversely proportional to the pump power, and is therefore sensitive to drifts in the laser power. Dividing instead by the geometric mean of signal and idler counts cancels the linear pump-power dependence exactly, so that $\widetilde{\mathrm{CAR}}$ is independent of pump-power fluctuations and reflects only the spatial mode overlap between the signal and idler modes. This is essential for the experimental distance defined below, which compares $\widetilde{\mathrm{CAR}}$ values measured across a full scan of idler modes.

\begin{equation}
   dist^{(exp)}(\Phi_{k}^{(1)} ,\Phi_{l}^{(1)} ) = \frac{1}{K}\sum_{m=1}^K \Bigg | \frac{ \widetilde{CAR}(k,m)}{\max_{m'}  \widetilde{CAR}(k,m')} - \frac{ \widetilde{CAR}(l,m)}{\max_{m''}  \widetilde{CAR}(l,m'')} \Bigg |^2
\end{equation}
A heuristic we discovered is that $ dist(\Phi_{k}^{(1)} ,\Phi_{l}^{(1)} ) \approx  dist^{(exp)}(\Phi_{k}^{(1)} ,\Phi_{l}^{(1)} )$.
The theoretical distance
and the experimental (heuristic) distance both
measure how different the two mode shapes are in real space. If two modes are close in shape, their overlaps with every idler mode are close, so $dist $ and ${dist}^{({exp})}$ are small. If the modes are far apart in shape, at least some idler mode will overlap very differently with the two, so the distances are large. The two distances are therefore monotonically related, they both measure how different  two modes are. 

\section{Experimental Setup}

\begin{figure}[H]
   \includegraphics[width=1\textwidth,height=5cm]{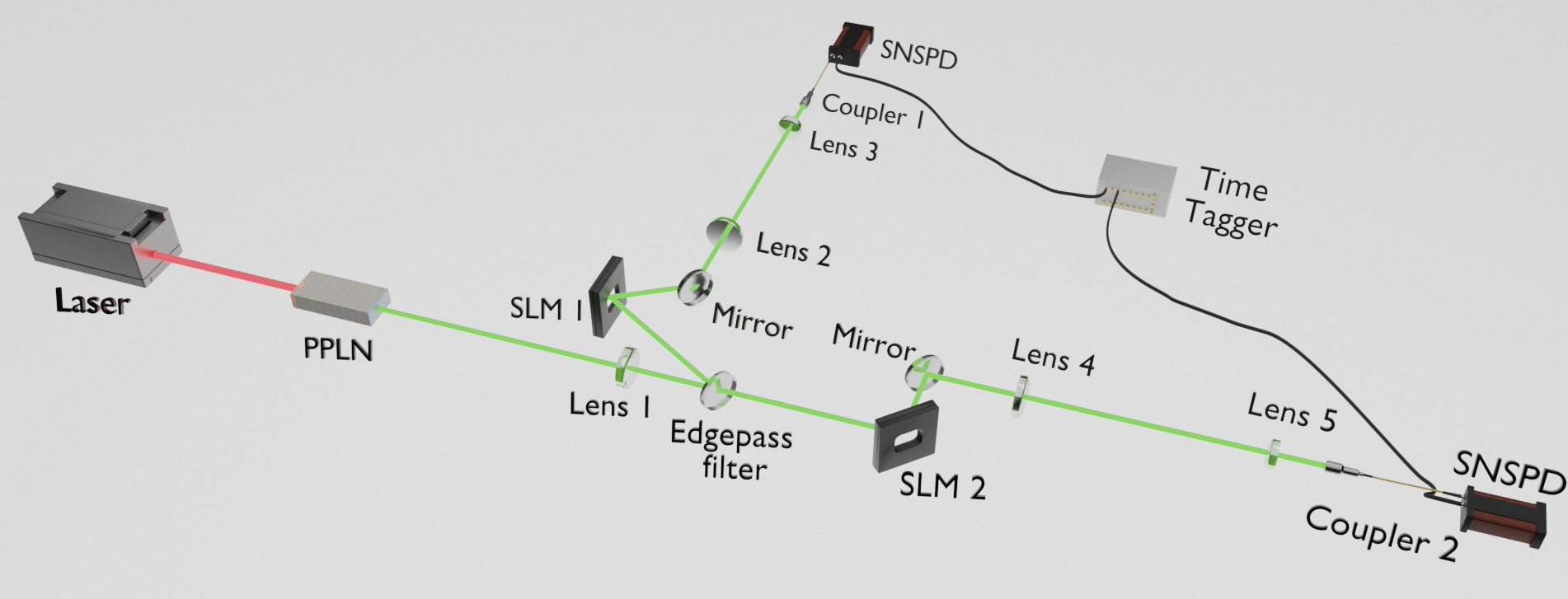}
   \centering
   \caption{\textbf{Experimental Setup:} A laser beam pumps a PPLN crystal to generate photon pairs. An edge-pass filter removes residual pump light.  The photon pairs are directed into two optical paths and spatially manipulated using SLMs (SLM 1 and SLM 2). Lens 1 with ($f_1 =400~\mathrm{mm}$) performs a fourier transform between crystal and SLM planes. After SLM 1 we placed a 4-f system of Lens 2 ($f_2 = 200~\mathrm{mm}$) and Lens 3 ($f_3 = 50~\mathrm{mm}$), for SLM 2 we placed a 4f system of Lens 4 ($f_4 = 200~\mathrm{mm}$) and Lens 5 ($f_5 = 50~\mathrm{mm}$).
   The photons are coupled into single-mode fibers and detected by SNSPDs. Coincidence and accidental events are recorded using time tagger. }
   \label{Experiment_setup}
\end{figure}

The experimental setup, illustrated in Fig. \ref{Experiment_setup}, is designed to generate spatially entangled photon pairs through SPDC. The SPDC process is driven by a pump laser operating at a wavelength of $\lambda_p=775.87~\mathrm{nm}$, with an average optical power of $2.8~\mathrm{mW}$ and a beam waist radius of $w_p\approx246.3~\mu\mathrm{m}$. The pump beam is incident on a nonlinear crystal (HCP Photonics) with dimensions ($2~\mathrm{mm} \times3~\mathrm{mm} \times1~\mathrm{mm}$), where signal-idler photon pairs are generated. The generated signal-idler photons are spatially separated using a Semrock FF01-1535/LP-25 single-edge long-pass optical filter. A 2-f optical system, consisting of a lens with focal length $f_1=400~\mathrm{mm}$, maps the crystal plane onto its Fourier plane, where the two SLMs are positioned in the respective signal and idler arms. This configuration allows the SLMs to independently modulate the transverse spatial phase of the photons in the Fourier plane of the crystal. 

Following the SLMs, each arm contains a 4-f imaging system that couples the modulated spatial modes into single-mode fibers for photon detection. The collection optics in both signal and idler arm consist of two lenses with focal lengths $f_2 = f_4=200~\mathrm{mm}$ and $f_3 = f_5=50~\mathrm{mm}$. These systems provide the required magnification for matching the selected spatial modes to the fiber modes. The fiber-coupled single-photon detectors consequently measure projections onto the spatial modes programmed by the SLMs. The transverse beam waists are related between the crystal and SLM planes through the Fourier transform optical system. For the signal and idler photons, the corresponding beam waist radii at the crystal plane are given by, $w_s=w_i=\frac{\sqrt{2}}{\sigma_c}$. while the pump beam waist is related to its transverse momentum bandwidth by, $w_p=\frac{\sqrt{2}}{\sigma_p}$. At the SLM plane, the corresponding signal and idler beam waist radii are determined by the Fourier transform scaling, $w_s^{(\mathrm{SLM})}=
\frac{\lambda_s f_1}{\pi w_s}$,
and
$w_i^{(\mathrm{SLM})}=
\frac{\lambda_i f_1}{\pi w_i}$, where $\lambda_s,\lambda_i$ are the signal and idler wavelengths, respectively.

\section{Results}
 
\begin{figure}%
    \centering
    \begin{minipage}{5.7cm}
        \centering
        \begin{picture}(0,0)
            \put(-15, 130){\textbf{(a)}} 
        \end{picture}%
        \includegraphics[width=6.5cm,height=5cm]{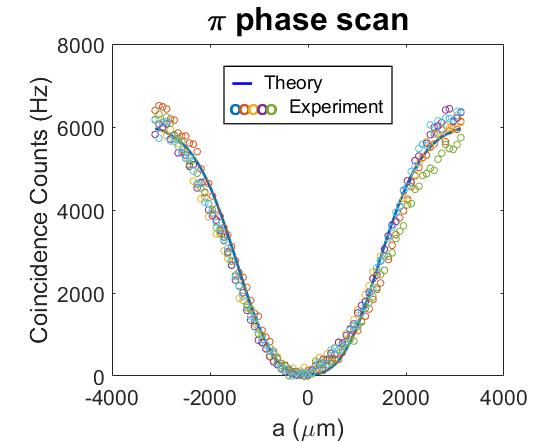}
    \end{minipage}
    \hspace{0.5cm} 
    \begin{minipage}{5.7cm}
        \centering
        \begin{picture}(0,0)
            \put(-15, 130){\textbf{(b)}} 
        \end{picture}%
        \includegraphics[width=6.5cm,height=5cm]{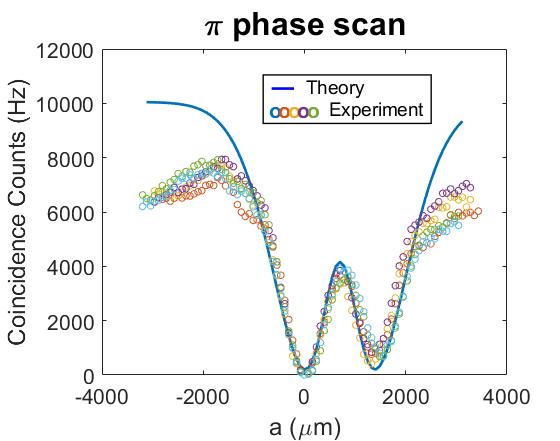}
    \end{minipage}
    
    \caption{\textbf{Experiment verification:}  $\pi$  phase scan to measure the parameters $w_p,w_c$ by fitting the experimental coincidence counts for $P_{coinc}(a,-a)$ [(a)] and $P_{coinc}(a,a)$ [(b)] to the theoretical calculation eq.\ref{eq:Pr_minus} and eq.\ref{eq:Pr_plus}. The integration time is $30s$. In both figures [(a),(b)] we subtracted the minimum number of coincidence counts $\min P_{coinc}(a,-a) = 4.101 \text{ kHz} $ and  $\min P_{coinc}(a,a) = 3.82 \text{ kHz} $. The open circles in different colors represent independent experimental realizations, showcasing the noise fluctuations during measurements. }  %
    \label{fig:piscan}%
\end{figure}

 We follow  \cite{srivastav2022characterizing} to characterize the parameters $\sigma_c, \sigma_p$ by performing  $\pi$ phase step scan (for details, see Appendix \ref{piscan}).
    By fitting our experimental data to eq.\ref{eq:Pr_minus},  eq.\ref{eq:Pr_plus} (see Fig.\ref{fig:piscan}) we obtain 
    $\sigma_c =  20752  {\text{rad}}/{\text{m}}$ and $\sigma_p = 5962.3 {\text{rad}}/{\text{m}} $. As a result $w_s ^{(exp)} = w_i^{(exp)} =  68.15\mu \text{m}$ and $w_p^{(exp)} = 237.19 \mu \text{m}$. We notice that $w_p^{(exp)}$ is close to the predicted value $w_p = 245.1 \mu \text{m}$. On the other hand, $w_s^{(SLM)} = w_i^{(SLM)} = 2.9 \text{mm} $, and the magnification factor
    ${w_s^{(SLM)}}/{w_{s}^{(0)}} \approx 2.775$  is smaller than  ${f_2}/{f_3} = 4$, where $w_{s}^{(0)} = \frac{\lambda_{s} f_{fiber}}{\pi w_{SMF}} $ is the back-propagated  signal radius at the coupler , 
    $w_{SMF} = 5.2 \mu \text{m}$ is the radius of the single mode fiber and $f_{fiber} = 11 \text{mm}$ is the focal length of Coupler 1. The reason is that the signal and idler coupler lenses are slightly focusing the beam to couple more light into the fiber. The actual beam waist has to be $w_{out} = \frac{f_3}{f_2} w_s^{(SLM)}  = 0.725 \mu\text{m} $.

\subsection{Anti-correlation}
An important property of the SPDC state $\ket{\Psi_{\mathrm{SPDC}}}$ is the anti-correlation between the orbital angular momentum (OAM) modes of the signal and idler photons.
If we decompose the SPDC state  into LG modes, we get
\begin{equation}
    \ket{\Psi_{SPDC}} \propto \sum_{l_s,p_s} \sum_{l_i,p_i} C_{p_s,p_i}^{l_s,l_i} \ket{l_s,p_s ; l_i,p_i},  \label{eq:30}
\end{equation}
where $l_s,l_i$ are the azimuthal numbers and $p_s,p_i$ are the radial numbers of signal and idler, respectively. From the conservation of orbital angular momentum (OAM)  we have $l_p = l_i + l_s$ \cite{yao2011angular, miatto2011full,valencia2021entangled, torres2003quantum,miatto2012bounds,miatto2012spatial,sevilla2024spectral}.  In our case, we assume that the pump is a Gaussian beam, which means that 
$l_p = 0$, which implies that $l_s =-l_i$. 
The transition amplitudes are $C_{p_s,p_i}^{l_s,l_i} = \braket {l_s,p_s ; l_i,p_i}{\Psi_{SPDC} } $, which directly depends on 
 $w_p,w_s,w_i$  the beam widths for the pump, signal, and idler beams  (see Appendix \ref{sec:transproba}). Note that $\gamma_i = \frac{w_p}{w_i}$ and $\gamma_s = \frac{w_p}{w_s}$, and we assume that $\gamma_i = \gamma_s = \gamma$. From the previous results, we can estimate that the experimental value of $\gamma$ is $  \gamma^{(exp)} \approx \frac{w_p^{(exp)}}{w_s^{(exp)}} = 3.48$.
 If we increase $\gamma $ then we can make the transition probabilities broader over the azimuthal number $l = |l_s| =|l_i|$, allowing us to have access to higher order modes.

\begin{figure}%
    \centering
    \begin{minipage}{5.7cm}
        \centering
        \begin{picture}(0,0)
            \put(-15, 110){\textbf{(a)}} 
        \end{picture}%
        \includegraphics[width=6cm,height=5cm]{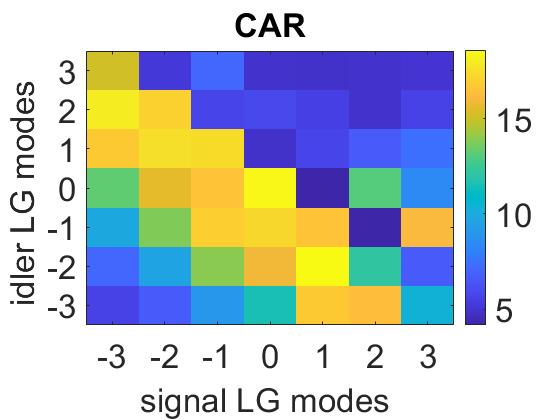}
    \end{minipage}
    \hspace{0.5cm} 
    \begin{minipage}{5.7cm}
        \centering
        \begin{picture}(0,0)
            \put(-15, 110){\textbf{(b)}} 
        \end{picture}%
        \includegraphics[width=6cm,height=5cm]{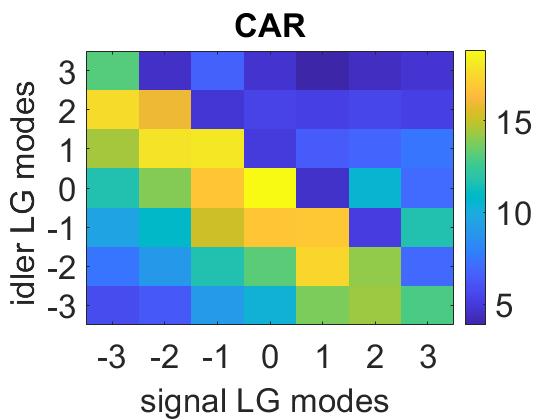}
    \end{minipage}
    
    \caption{\textbf{Conservation of Orbital Angular Momentum:} CAR values between LG modes in signal and idler channel for 2 realizations [(a),(b)] of the same experiment. The anti-diagonal elements prove the anti-correlation relation  $l_s +l_i =0$ between signal and idler orbital modes of the SPDC state.}%
    \label{fig:LGorthog}%
\end{figure}

If we project the SPDC state onto the joint mode $\bra{l_s,l_i}$, the coincidence counts are given by
$
    \left| \braket{l_s,l_i}{\Psi_{\mathrm{SPDC}}} \right|^2 \propto \delta_{l_s,-l_i},
    \label{eq:oam_anticorr}
$
so that only pairs with $l_i = -l_s$ are detected in coincidence, while all other combinations are suppressed. The Kronecker delta thus encodes a strict one-to-one mapping between the signal and idler OAM modes: detecting the signal photon in mode $l$ heralds the idler photon in mode $-l$. This anti-correlation is the resource that underpins the use of SPDC as a source of high dimensional entangled OAM states, and it also provides a convenient way to verify the quality of the spatial-mode overlap in the experiment. As we show in Fig.~\ref{fig:LGorthog}, the measured Coincidence  to Accidental Ratio (CAR) matrix is strongly diagonal in the $(l_s,-l_i)$ basis, with off-diagonal elements suppressed, which is in good agreement with the ideal anti-correlated prediction. For a definition of CAR see Appendix \ref{CARappendix}
.

Although the coincidence matrix is dominated by the anti-diagonal, the off-diagonal elements are not exactly zero. These residual counts are a direct consequence of imperfections in the SLM holograms used to generate and analyze the LG modes. In practice, the finite pixelation of the SLM, together with deviations from the ideal phase profile and inter-pixel crosstalk, causes the modulated beam to deviate slightly from a pure LG mode. As a result, a photon prepared in mode $l$ has a small probability of being detected in a mode $l' \neq l$, which explains the non-zero off-diagonal.

Two complementary strategies can mitigate this systematic error. The first is to apply Procrustean filtering, which uses local operations on the signal and idler beams—typically by adjusting the diffraction efficiencies of the SLM gratings—to equalize the amplitudes of the OAM modes and thereby approximate a maximally entangled state \cite{dada2011experimental}. The second approach, introduced in the context of entanglement certification with two measurement bases, treats imperfect holograms as a known source of crosstalk and mode dependent loss \cite{bavaresco2018measurements}. By characterizing the measurement process 
and incorporating the resulting probability matrices into the fidelity bound calculation, one can obtain systematic error corrected estimates that closely match the ideal predictions.

\subsection{Distance measurements}

\begin{figure}[htbp]  
    \centering

    \begin{minipage}{0.48\textwidth}
        \centering
        \begin{tikzpicture}
            \node[anchor=south west, inner sep=0] (image) at (0,0) {\includegraphics[width=\linewidth,height=6cm]{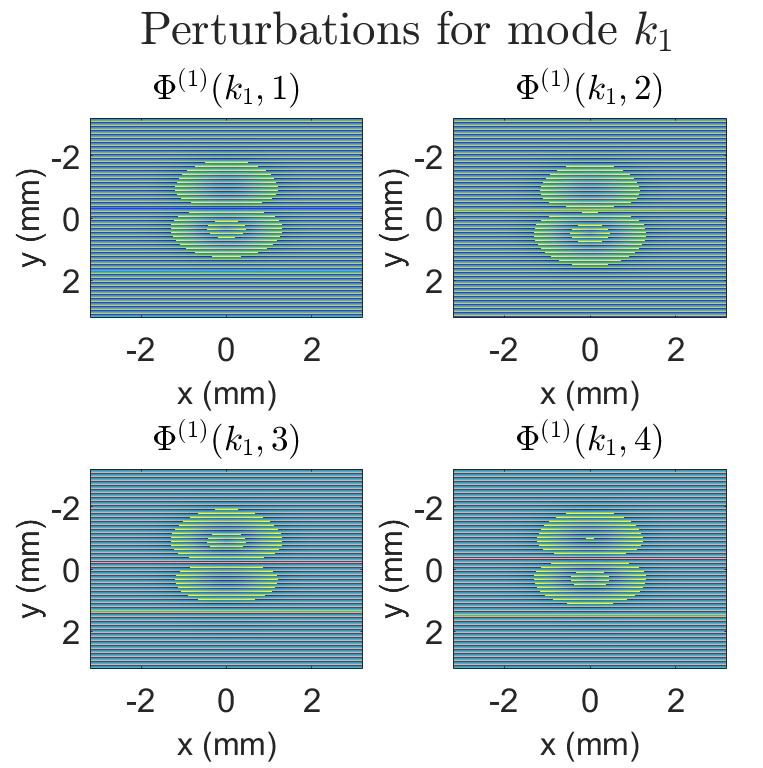}};
            \node[anchor=north west, xshift=-4pt, yshift=2pt] at (image.north west) {\textbf{(a)}};
        \end{tikzpicture}
    \end{minipage}\hfill
    \begin{minipage}{0.48\textwidth}
        \centering
        \begin{tikzpicture}
            \node[anchor=south west, inner sep=0] (image) at (0,0) {\includegraphics[width=\linewidth,height=6cm] {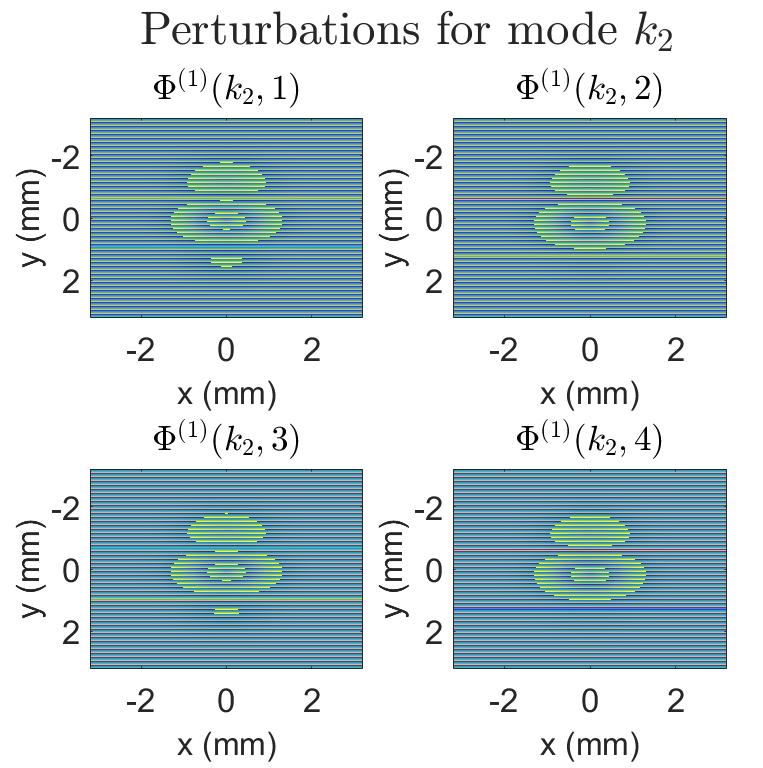}};
            \node[anchor=north west, xshift=-4pt, yshift=2pt] at (image.north west) {\textbf{(b)}};
        \end{tikzpicture}
    \end{minipage}

    \vspace{0.3cm}

    \begin{minipage}{0.31\textwidth}
        \centering
        \begin{tikzpicture}
            \node[anchor=south west, inner sep=0] (image) at (0,0) {\includegraphics[width=4.1cm,height=4cm]{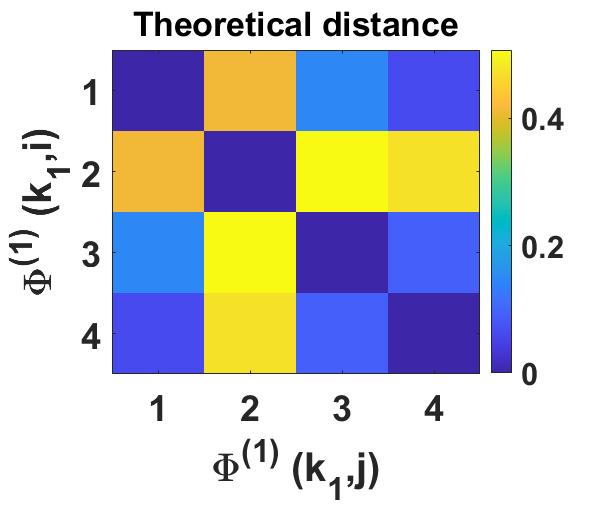}};
            \node[anchor=north west, xshift=-4pt, yshift=2pt] at (image.north west) {\textbf{(c)}};
        \end{tikzpicture}
    \end{minipage}\hfill
    \begin{minipage}{0.31\textwidth}
        \centering
        \begin{tikzpicture}
            \node[anchor=south west, inner sep=0] (image) at (0,0) {\includegraphics[width=4.1cm,height=4cm]{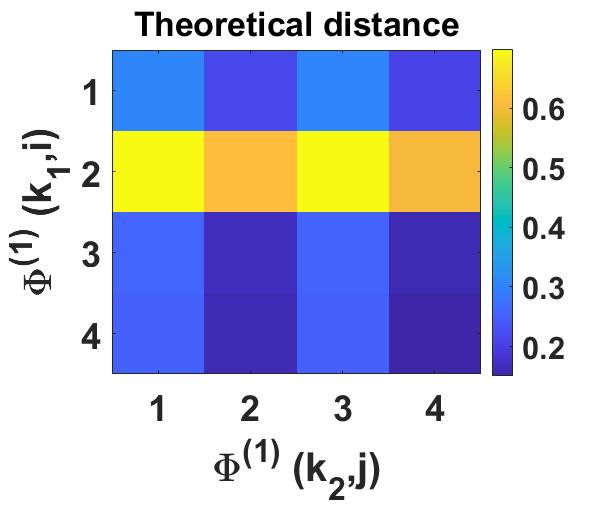}};
            \node[anchor=north west, xshift=-4pt, yshift=2pt] at (image.north west) {\textbf{(d)}};
        \end{tikzpicture}
    \end{minipage}\hfill
    \begin{minipage}{0.31\textwidth}
        \centering
        \begin{tikzpicture}
            \node[anchor=south west, inner sep=0] (image) at (0,0) {\includegraphics[width=4.1cm,height=4cm]{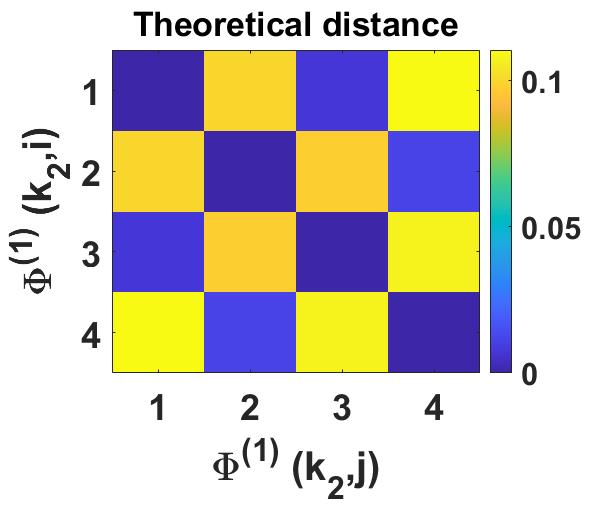}};
            \node[anchor=north west, xshift=-4pt, yshift=2pt] at (image.north west) {\textbf{(e)}};
        \end{tikzpicture}    
    \end{minipage}
    
    \vspace{0.3cm}

    \begin{minipage}{0.31\textwidth}
        \centering
        \begin{tikzpicture}
            \node[anchor=south west, inner sep=0] (image) at (0,0) {\includegraphics[width=4.1cm,height=4cm]{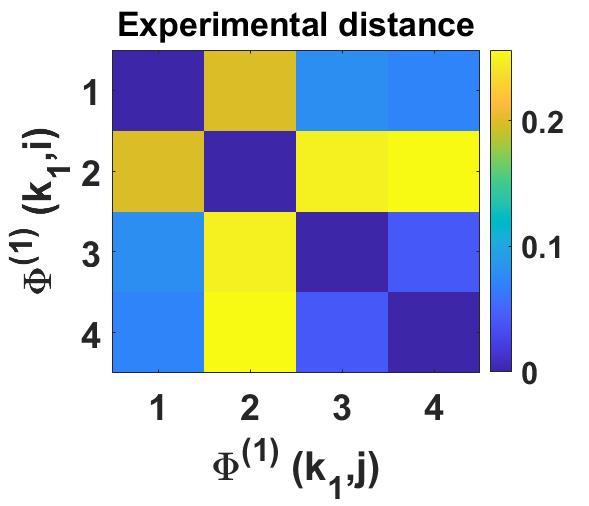}};
            \node[anchor=north west, xshift=-4pt, yshift=2pt] at (image.north west) {\textbf{(f)}};
        \end{tikzpicture}
    \end{minipage}\hfill
    \begin{minipage}{0.31\textwidth}
        \centering
        \begin{tikzpicture}
            \node[anchor=south west, inner sep=0] (image) at (0,0) {\includegraphics[width=4.1cm,height=4cm]{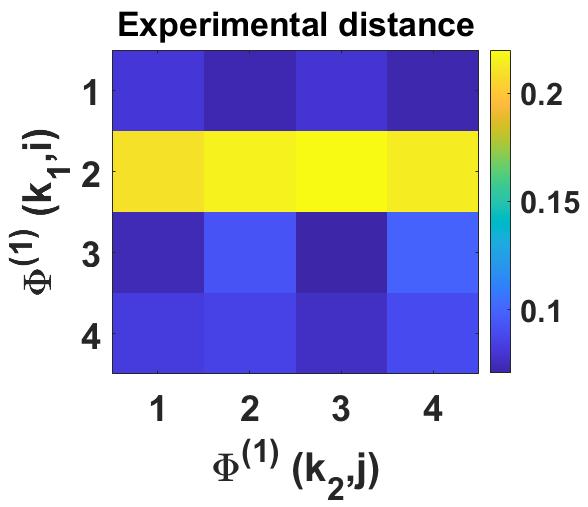}};
            \node[anchor=north west, xshift=-4pt, yshift=2pt] at (image.north west) {\textbf{(g)}};
        \end{tikzpicture}
    \end{minipage}\hfill
    \begin{minipage}{0.31\textwidth}
        \centering
        \begin{tikzpicture}
            \node[anchor=south west, inner sep=0] (image) at (0,0) {\includegraphics[width=4.1cm,height=4cm]{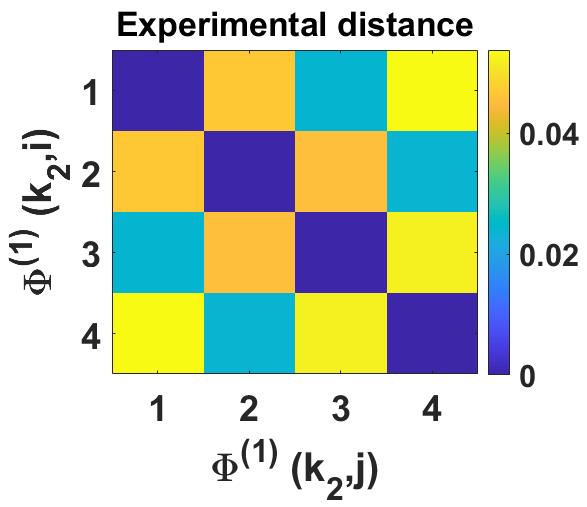}};
            \node[anchor=north west, xshift=-4pt, yshift=2pt] at (image.north west) {\textbf{(h)}};
        \end{tikzpicture}
    \end{minipage}

    \caption{\textbf{Comparison between theory and experiment: } (a,b) We display the phase holograms $\Phi^{(1)}(k_1,i),\Phi^{(1)}(k_2,j)$ applied to the SLM for the $J=4$ perturbations of modes $k_1$ and $k_2$. (c-e) The middle row shows the theoretical predictions for the distance between the  perturbed modes.  (f-h) The bottom row shows the experimental results for the distance between the  perturbed modes.}
    \label{fig:piover40}
\end{figure}

\begin{figure}[htbp]  
    \centering

    \begin{minipage}{0.31\textwidth}
        \centering
        \begin{tikzpicture}
            \node[anchor=south west, inner sep=0] (image) at (0,0) {\includegraphics[width=4.1cm,height=4cm]{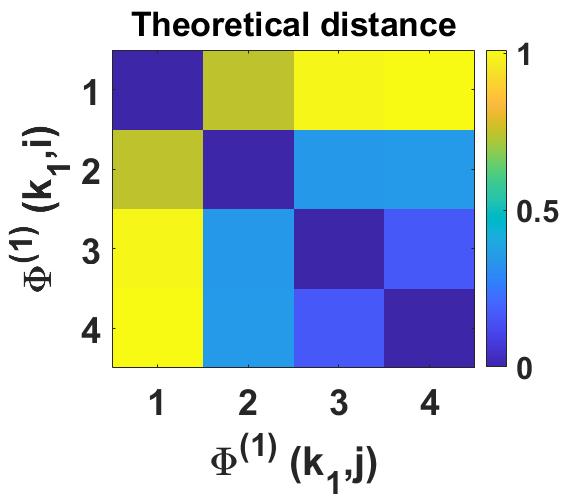}};
            \node[anchor=north west, xshift=-4pt, yshift=2pt] at (image.north west) {\textbf{(a)}};
        \end{tikzpicture}
    \end{minipage}\hfill
    \begin{minipage}{0.31\textwidth}
        \centering
        \begin{tikzpicture}
            \node[anchor=south west, inner sep=0] (image) at (0,0) {\includegraphics[width=4.1cm,height=4cm]{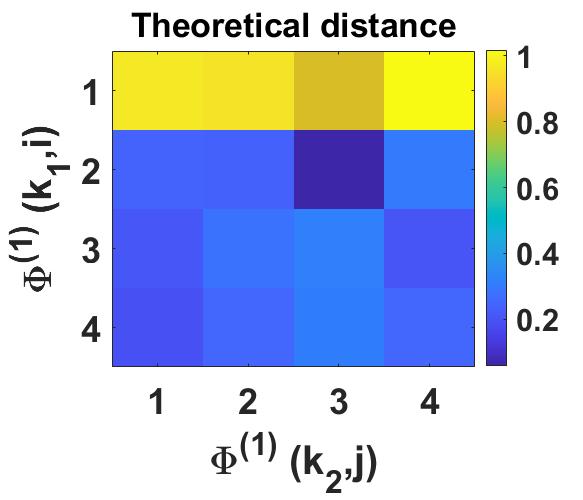}};
            \node[anchor=north west, xshift=-4pt, yshift=2pt] at (image.north west) {\textbf{(b)}};
        \end{tikzpicture}
    \end{minipage}\hfill
    \begin{minipage}{0.31\textwidth}
        \centering
        \begin{tikzpicture}
            \node[anchor=south west, inner sep=0] (image) at (0,0) {\includegraphics[width=4.1cm,height=4cm]{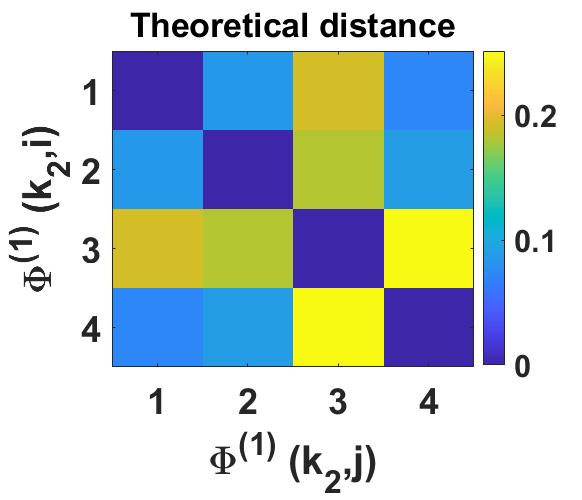}};
            \node[anchor=north west, xshift=-4pt, yshift=2pt] at (image.north west) {\textbf{(c)}};
        \end{tikzpicture}
    \end{minipage}

    \vspace{0.3cm}

    \begin{minipage}{0.31\textwidth}
        \centering
        \begin{tikzpicture}
            \node[anchor=south west, inner sep=0] (image) at (0,0) {\includegraphics[width=4.1cm,height=4cm]{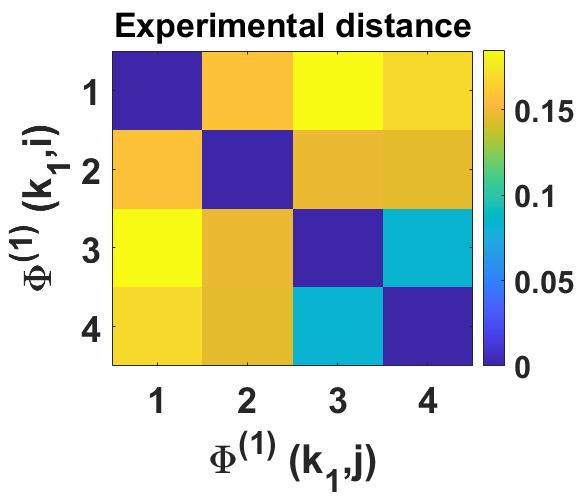}};
            \node[anchor=north west, xshift=-4pt, yshift=2pt] at (image.north west) {\textbf{(d)}};
        \end{tikzpicture}
    \end{minipage}\hfill
    \begin{minipage}{0.31\textwidth}
        \centering
        \begin{tikzpicture}
            \node[anchor=south west, inner sep=0] (image) at (0,0) {\includegraphics[width=4.1cm,height=4cm]{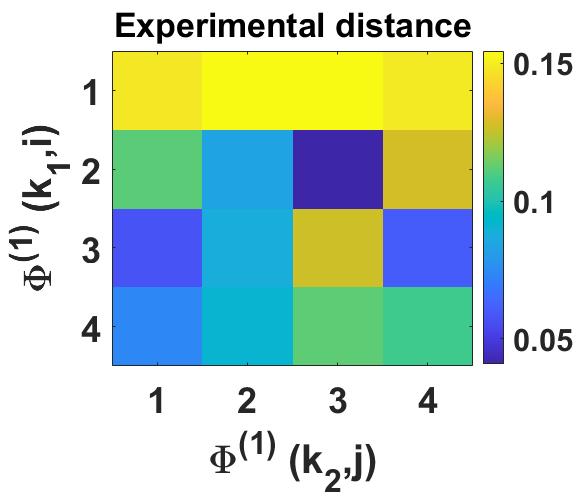}};
            \node[anchor=north west, xshift=-4pt, yshift=2pt] at (image.north west) {\textbf{(e)}};
        \end{tikzpicture}
    \end{minipage}\hfill
    \begin{minipage}{0.31\textwidth}
        \centering
        \begin{tikzpicture}
            \node[anchor=south west, inner sep=0] (image) at (0,0) {\includegraphics[width=4.1cm,height=4cm]{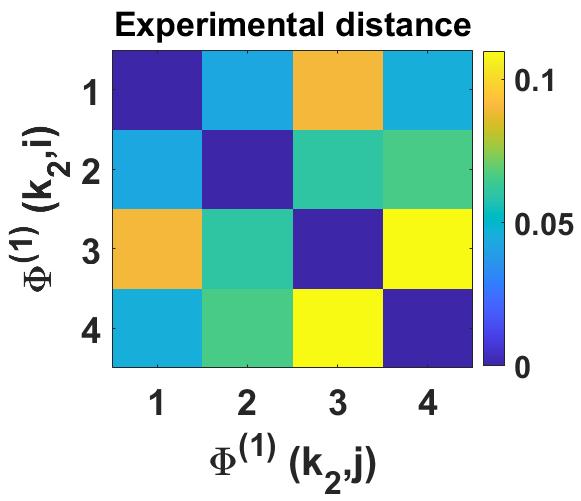}};
            \node[anchor=north west, xshift=-4pt, yshift=2pt] at (image.north west) {\textbf{(f)}};
        \end{tikzpicture}
    \end{minipage}

    \caption{\textbf{Comparison between theory and experiment: } Theoretical and experimental distance between the $J=4$ perturbed modes for $\delta = \frac{\pi}{10}$. The top row shows the theoretical predictions (a-c) and the bottom row shows the experimental results (d-f).}
    \label{fig:piover10}
\end{figure}

 We apply $J=4$ independent small random perturbation $ \vec{\theta}^{(k,j)} = \vec{\theta}^{(k)} + d\vec{\theta}^{(k,j)}$ on the corresponding angle vectors $ \vec{\theta}^{(k)}$,
where $d\vec{\theta}^{(k,j)}$ is a randomly distributed vector satisfying $\left| d\vec{\theta}^{(k,j)} \right| < \delta$, and $\delta$ is the threshold.
The corresponding perturbed modes are $\Phi^{(1)}(k_1,i)$ with $i=1,...,J$ and 
$\Phi^{(1)}(k_2,j)$ with $j=1,...,J$.
In Fig. \ref{fig:piover40},\ref{fig:piover30},\ref{fig:piover20},\ref{fig:piover10} we can see the theoretical and experimental 
distances between perturbed modes
\begin{equation}
    dist(\Phi^{(1)}(k_1,i),\Phi^{(1)}(k_2,j)) \hspace{5mm} \text{and}  \hspace{5mm}  dist^{(exp)}(\Phi^{(1)}(k_1,i),\Phi^{(1)}(k_2,j))
\end{equation}
for different values of $\delta \in \left \{\frac{\pi}{40},\frac{\pi}{30}, \frac{\pi}{20},\frac{\pi}{10} \right \}$. The distance metric quantifies the distinguishability between two modes: a value close to zero indicates that the modes are nearly identical, while a large value indicates that they are well-separated in the Hilbert space. Crucially, the experimental distance matrices ($\text{dist}^{(\text{exp})}$) closely follow the theoretical predictions ($\text{dist}$) for the different values of $\delta$. The small discrepancies between theory and experiment, visible as slight color variations and numerical offsets in the color bars, are primarily due to experimental imperfections, such as alignment drift, SLM hologram cross-talk, and detection noise.

Several trends emerge from the distance matrices. At the smallest perturbation ($\delta = \pi/40$), the same-mode distance matrices between $\Phi^{(1)}(k,i)$ and $\Phi^{(1)}(k,j)$ (with $k=k_1$ or $k=k_2$) have a zero diagonal, while the off-diagonal elements range from $0.05$ to $0.5$ (Fig.~\ref{fig:piover40}(c),(e)), broadly matching the perturbation scale. The cross-mode matrices between $\Phi^{(1)}(k_1,i)$ and $\Phi^{(1)}(k_2,j)$ show a clear separation between the two rotated bases, with distances ranging from $0.2$ to $0.7$ (Fig.~\ref{fig:piover40}(d)), confirming that the perturbed modes remain highly distinguishable and that the basis is robust to small misalignments. At the largest perturbation ($\delta = \pi/10$), this distinction degrades: the same-mode distances now span $0.2$ to $1$ (Fig.~\ref{fig:piover10}(a),(c)), comparable to the cross-mode range of $0.2$ to $0.7$ (Fig.~\ref{fig:piover10}(b)). Finally, for every $\delta$ there exists an index $i_{\max}$ for which $\text{dist}(\Phi^{(1)}(k_1,i_{\max}),\Phi^{(1)}(k_2,j))$ is much larger than for $i \neq i_{\max}$, appearing as a horizontal line in Figs.~\ref{fig:piover40}(d), \ref{fig:piover10}(b), \ref{fig:piover30}(b), and \ref{fig:piover20}(b); this line persists across all four perturbation levels, indicating that the anomalous separation of mode $i_{\max}$ is not an artifact of a particular $\delta$ but a stable feature of the mode set that can distinguish different patterns.

The experimental and theoretical distance matrices agree up to an overall factor, but no single global scale factor can reconcile all entries simultaneously, because the discrepancy is structural rather than uniform. It originates from effects that are inherently mode-dependent, like mode-dependent collection efficiency, SLM hologram cross-talk, alignment sensitivity, and photon-counting noise.  To separate the common factor from the mode-dependent mismatch  in each comparison, we introduce an optimal scaling factor that is determined separately for each case and each experimental realization, chosen to minimize the mismatch  between the two matrices in the Frobenius norm; the remaining discrepancy is then quantified by the scaled Frobenius error defined in the next section.

  \begin{figure}[H]
   \includegraphics[width=0.8\textwidth,height=8cm]{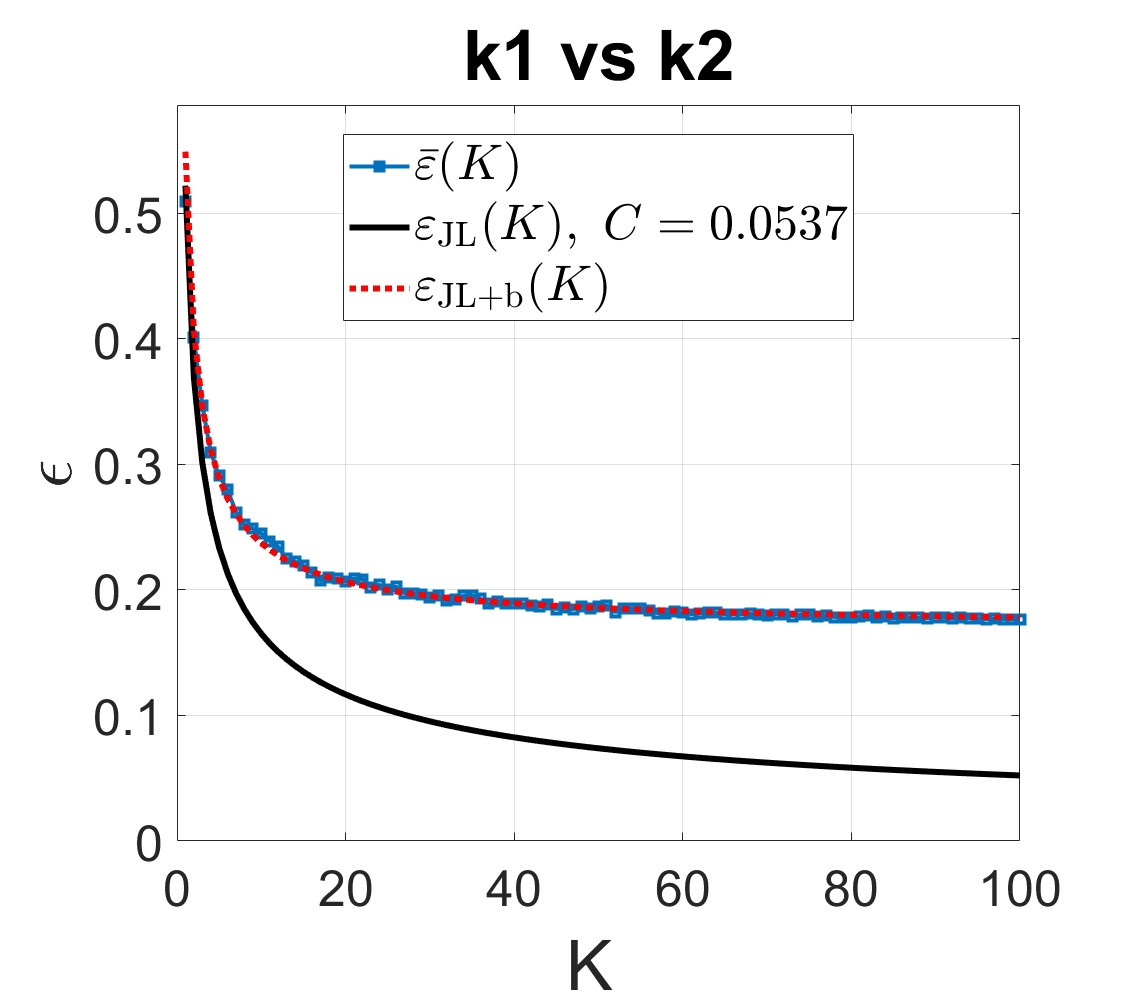}
   \centering
   \caption{\textbf{Frobenius error:} Theoretical and experimental plots of the Frobenius error $\bar{\varepsilon}(K)$ and the theoretical Johnson-Lindenstrauss (JL) fit $\varepsilon_{\mathrm{JL+b}}(K)$ which also incorporates the experimental noise $\sqrt{b}$. We also plot the noise-free JL scaling $\varepsilon_{\mathrm{JL}}(K)$. For cross modes case ($k_1,k_2$) we estimated  the fitted constants $C = 0.0537$ and ${b} = 0.0289 $.}
   \label{Error}
\end{figure}

\subsection{Compressed distance and Johnson--Lindenstrauss }
\label{sec:jl_scaling}
We want to find the minimum number of projections $K\leq K_{\max} =100$ such that the theoretical and experimental distances are $\epsilon$ -close. We need to describe how the experimental distance is computed for different number of projections \(K\), how the error $\epsilon$ is quantified, and how the result is compared to the Johnson--Lindenstrauss (JL) lemma.

\subsubsection{Experimental distance at finite \texorpdfstring{\(K\)}{K}}

For a fixed pair of modes (e.g.  \(k_1\) versus \(k_2\)), we have access to \(J=4\) perturbations of each mode, indexed by  \(j=1,\dots,J\).
For a number of projections \(K \le K_{\max}\), we draw a random subset  $\mathcal{S}_K \subset \{1,\dots,K_{\max}\}$ with $ |\mathcal{S}_K| = K$.
The truncated experimental distance matrix  is 
\begin{equation}
    E^{(K)}_{ij} = \frac{1}{K}\sum_{m \in \mathcal{S}_K}
    \Big| \widetilde{\mathrm{CAR}}_{k_1,i}(m) - \widetilde{\mathrm{CAR}}_{k_2,j}(m) \Big|,
    \label{eq:E_K}
\end{equation}
where $\widetilde{\mathrm{CAR}}_{k_1,i}(m)$ is the normalized CAR between modes $\Phi^{(1)}_{k_1,i}$ and $\Phi^{(2)}_{m}$. The $i,j=1,...,J$ are the different perturbations. 
The choice of a \emph{random} subset \(\mathcal{S}_K\), rather than the first \(K\) entries, is essential and acts as the discrete analogue of the random projection in the JL lemma.

\subsubsection{The error metric }

Let \(T\) be the theoretical distance matrix computed from the full spatial profiles, with entries $T_{i,j} = dist(\Phi^{(1)}(k_1,i),\Phi^{(1)}(k_2,j)) $, and let \(E^{(K)}\) be the experimental matrix in Eq.~\eqref{eq:E_K}. 
We consider the relative Frobenius error after an optimal global rescaling:
\begin{equation}
    \varepsilon(K) = \frac{\|T - s(K)\,E^{(K)}\|_F}{\|T\|_F},
    \qquad
    s(K) = \frac{\langle T, E^{(K)}\rangle_F}{\langle E^{(K)}, E^{(K)}\rangle_F}.
    \label{eq:eps_scaled}
\end{equation}
The factor \(s(K)\) removes any constant multiplicative offset between theory and experiment (e.g. a difference in detection efficiency), so that \(\varepsilon(K)\) measures only the \emph{shape} mismatch. This is the metric we use for the JL comparison in the following.

Next, we average over \(n_{\mathrm{trials}}\) independent random subsets \(\mathcal{S}_K\) for each \(K\), to suppress the sampling noise of the subset choice:
\begin{equation}
    \bar{\varepsilon}(K) = \frac{1}{n_{\mathrm{trials}}}
    \sum_{t=1}^{n_{\mathrm{trials}}} \varepsilon^{(t)}(K).
\end{equation}
All results reported below use \(n_{\mathrm{trials}} = 100\). The JL lemma bounds the \emph{probability} that a random projection distorts a distance by more than \(\varepsilon\). The corresponding deterministic quantity is the \emph{expected} distortion over the random choice of projection. Averaging \(\varepsilon^{(t)}(K)\) over \(n_{\mathrm{trials}}\) independent random subsets estimates this expectation. A single subset gives a noisy estimate of \(\varepsilon(K)\), while the average converges to the JL prediction as \(n_{\mathrm{trials}}\) grows. In this sense, the quantity \(\bar{\varepsilon}(K)\) plotted in the Figure \ref{Error} is the experimental estimate of the JL distortion at  \(K\) number of projections.

\subsubsection{Johnson--Lindenstrauss scaling}

The JL lemma states that a set of \(n\) points in a high-dimensional space can be embedded into \(K\) dimensions by a random projection such that all pairwise distances are preserved up to a relative distortion \(\varepsilon\), with probability at least \(1-\delta\), provided that
\begin{equation}
    K \;\ge\; \frac{C\ln(n/\delta)}{\varepsilon^2}
    \label{eq:JL}
\end{equation}
Equivalently, for a fixed number of projections \(K\), the distortion scales as
\begin{equation}
    \varepsilon^2(K) \;=\; \frac{C\ln(n/\delta)}{K} \;+\; b
    \label{eq:JL_scaling}
\end{equation}
where \(C\) is a constant and \(b \ge 0\) accounts for measurement noise and any residual systematic mismatch between theory and experiment.
We fit Eq.~\eqref{eq:JL_scaling} to the experimental curve \(\bar{\varepsilon}(K)\) by linear regression in the variable \(1/K\),
\begin{equation}
    \bar{\varepsilon}^2(K) = \frac{a}{K} + b,
    \qquad a = C\ln(n/\delta)
\end{equation}
The fit returns the constants \(C\) and \(b\), and the two theoretical curves
\begin{equation}
    \varepsilon_{\mathrm{JL}}(K) = \sqrt{\frac{a}{K}},
    \qquad
    \varepsilon_{\mathrm{JL+b}}(K) = \sqrt{\frac{a}{K} + b}
\end{equation}
which are compared to the measured \(\bar{\varepsilon}(K)\) in Figure \ref{Error}. The (JL) fit of Eq.~\eqref{eq:JL_scaling} yields a \(K\)-independent noise offset \(\sqrt{b}\), which is the plateau of the scaled-Frobenius error at large projection dimension (essentially the values the fitted curve $\varepsilon_{\mathrm{JL+b}}(K) $ approaches as \(K \to \infty\)). The noise offset $\sqrt{b}$  originates from Poisson counting statistics, noise of the measurement device, SLM hologram imperfections, and alignment drift. In Appendix \ref{sec:noise_exp} we compare the fitted offset to an independent experimental estimate obtained from repeated measurements of the same mode pair.

For the mode sets considered here we have that \(n = 2J = 8\) is the number of compared perturbed modes and \(\delta = 0.05\) is a \(95\%\) confidence level. The fitted \(C\) is quoted as an \emph{effective} constant, because the projection basis  of rotated Hermite--Gaussian modes is structured rather than drawn from a Gaussian ensemble \cite{KrahmerWard2011}.
For such structured data, the number of projections needed to preserve distances can be far below the worst-case JL estimate \cite{KrahmerWard2011}, while still following the \(K \sim \ln(n/\delta)/\varepsilon^2\) scaling. The fitted constant \(C\) absorbs this structure: a value of \(C\) smaller than the worst case constants quoted in the literature \cite{DasguptaGupta2003,FranklMaehara1988,JL1984} is the signature of a projection basis that is better matched to the data than a generic Gaussian matrix.
The worst case JL constant is not expected to be tight \cite{skorski2026optimal}, and \(C\) should be interpreted as the prefactor that best describes the observed scaling.

\begin{section}{Discussion}
We have demonstrated a heuristic method to calculate the distance between two patterns through a coincidence counts measurement and by projections of the patterns to $K = 100$ randomly rotated modes. Characterizing a system through basis measurements is utilized in quantum tomography \cite{nielsen2000quantum,paris2004quantum}. Standard tomography scales exponentially with the number of qubits (curse of dimensionality) \cite{obrien2004quantum,haah2017sample}, making complete reconstruction impractical for large-scale quantum devices \cite{gao2010quantum,lanyon2017efficient}. The trick is to use the sparsity of physical quantum states to reconstruct states using far fewer measurements \cite{gross2010quantum,cramer2010efficient,flammia2012quantum}. In our work we compress the distance information between two patterns and find that the minimum number of projections required to resolve it is $K_{\min} \approx 20$ (see Fig.~\ref{Error}).
Another important aspect is that the heuristic distance we defined is able to detect small fluctuations in a pattern, which can improve image resolution. 
This sensitivity directly connects to the concept of quantum super resolution, which refers to the ability to extract spatial or phase information beyond the classical diffraction limit by exploiting non classical correlations like entanglement \cite{giovannetti2004quantum,tsang2016quantum}. Unlike classical imaging, where small phase shifts or spatial separations blur into a single point due to the Rayleigh criterion, our measurement leverages the spatial entanglement of the SPDC biphoton to indirectly detect fluctuations. The fact that we can resolve a $\frac{\pi}{40}$
  perturbation implies that our scheme achieves a significant sensitivity enhancement. Future work will aim to demonstrate that entanglement can be exploited as a computational resource to surpass the classical shot noise limit in spatial metrology and super resolved imaging\cite{brida2010experimental,fuenzalida2022resolution,toninelli2019resolution}.

This compressed distance metric also connects directly to a broader family of protocols that use correlation measurements to extract information with fewer resources. In single pixel quantum ghost imaging, the phase embedded in a spatial pattern is retrieved from coincidence measurements without ever detecting the object with a spatially resolving detector \cite{sephton2023revealing}, and the same correlation structure has been shown to map onto Grover's quantum searching algorithm, revealing that ghost imaging is fundamentally a quantum search over the space of patterns \cite{gounden2026unveiling}. It is crucial to note that these advantages are not exclusive to entanglement: ghost imaging with thermal light demonstrates that classical intensity correlations can reproduce much of the same imaging behavior \cite{ghost_thermal_2004}. The unified framework of correlated imaging, quantum and classical, formalizes this by treating both cases as limits of a general correlation measurement \cite{correlated_imaging_2005}. Our heuristic distance sits naturally within this framework: it is a correlation-based estimator that compresses the two photon information into a single scalar, and  it achieves its sensitivity by exploiting the structure of the correlation rather than by performing full state reconstruction.

These results establish spatial entanglement as a practical resource for compact pattern discrimination. Compared with HOM-interference-based approaches such as the quantum optical neuron for image classification \cite{minati2026quantum} and quantum kernel evaluation \cite{bowie2024quantum}, our protocol requires no optimization of trainable weights. The distance is computed directly from the measured coincidence profiles, and different spatial modes can be distinguished without a training phase. Moreover, the same measurement is sensitive enough to resolve perturbations as small as a $\pi/40$ rotation of the mode basis.
Finally, the entire discrimination can be performed effectively with $K_{min} \approx 20$ random projections, a small measurement budget that makes the approach attractive for real-time data processing and low photon applications. 

The heuristic distance we have defined also points toward a natural connection with kernel methods and machine learning. In kernel-based learning, data are embedded into a high dimensional feature space where a kernel function 
$k(\boldsymbol{x},\boldsymbol{y})$
 measures similarity, and classification reduces to finding decision boundaries in that space \cite{scholkopf2002learning,shawe2001kernel}. Our heuristic distance can be used to define a kernel function on the space of spatial patterns, which compresses high-dimensional input into a compact scalar while preserving the structure relevant to discrimination \cite{hofmann2008kernel,1838}. This suggests that the distance could serve directly as a kernel for supervised classification of quantum states or spatial modes, where the classifier learns from a labeled training set of mode pairs. A promising next step would be to test whether the distance-based kernel outperforms classical kernels (e.g., linear or Gaussian) on tasks such as mode classification, pattern recognition, or anomaly detection \cite{cortes1995support,schuld2018supervised,havlicek2019supervised}. If the entanglement based kernel achieves higher classification accuracy or requires fewer training samples, it would provide a concrete operational advantage of the quantum resource beyond certification — extending this work into the domain of quantum-enhanced machine learning \cite{biamonte2017quantum,dunjko2018machine,huang2021power}.
 
\end{section}

\begin{section}{Conclusion}
    We have introduced and experimentally demonstrated a compressed distance metric between structured spatial patterns, built from the spatial correlations of SPDC biphotons. Rather than reconstructing the full transverse field or relying on direct mode-overlap estimation, we project each pattern onto $K=100$ randomly rotated Hermite Gaussian bases and estimate the distance from the normalized $\widetilde{\mathrm{CAR}}$. 

    We verified the protocol in two independent ways. First, the OAM anti-correlation of the SPDC state, $l_s + l_i = 0$, is recovered as a strongly diagonal CAR matrix in the $(l_s,-l_i)$ basis, confirming the quality of the spatial-mode overlap and establishing the detection of high-dimensional spatial correlations. Second, for the four perturbation thresholds $\delta \in \{\pi/40, \pi/30, \pi/20, \pi/10\}$, the experimental distance matrices reproduce the theoretical predictions across all four $ \delta$ levels, including the degradation of mode distinguishability at the largest perturbation and the persistent row associated with mode $i_{\max}$. The agreement between $\mathrm{dist}$ and $\mathrm{dist}^{(\mathrm{exp})}$ shows that the coincidence profile is a faithful, monotone encoding of the mode shape, and that a small number of correlation measurements suffices to discriminate patterns that differ by as little as a $\pi/40$ rotation.

 The distance between the patterns is computed directly from the measured matrices, with no further post-processing. This is possible because the Frobenius metric compares the full measured matrix to the theoretical one after an optimal global rescaling, so that the systematic hologram imperfections enter as a common, reproducible contribution to the error rather than as an unmodeled bias. The fact that the resulting error follows the JL scaling and reaches the noise floor at $K_{\min}\approx 20$ indicates that the relevant distance information is already contained in the raw measurements. This is analogous to the way machine-learning models operate on raw data: rather than explicitly isolating and removing each source of imperfection, the projection-based distance estimator learns the information distinguishing different patterns directly from the data, absorbing structured deviations into an effective description instead of correcting them term by term.

    These results establish spatial entanglement as a practical resource for compact pattern discrimination. The distance is a scalar computable from a modest number of coincidence measurements, which makes it attractive for real time post-processing and for low photon applications. Because it can be used directly as a kernel function, it provides a natural building block for quantum-enhanced machine-learning tasks such as classification on spatial modes. More broadly, the ability to extract the joint transverse momentum amplitude by phase only modulation in both arms offers a practical route to certifying high dimensional entanglement in continuous variable systems, and suggests that the same correlation structure can be exploited for sensing and imaging beyond the classical diffraction limit.
\end{section}

\section*{Acknowledgments}
This research was supported in part by ACC-New Jersey under grant number W15QKN18D0040.

\appendix
\numberwithin{equation}{section}

\section{Theory of SPDC}
\label{SPDC equations}
\begin{equation}
    \hat{H}_{SPDC} = \hat{H}_L + \hat{H}_{NL}
\end{equation}
with 
\begin{equation}
    \hat{H}_L = \sum_{\vec{k},s} \hbar \omega(\vec{k}) \big(\hat{a}^{\dagger}_{\vec{k}}(t)\hat{a}_{\vec{k}}(t)+\frac{1}{2}\big) 
\end{equation}
\begin{equation}
    \hat{H}_{NL} = \frac{1}{3} \zeta_{eff}^{(2)} \int d^3r \big( \hat{D}_p(\vec{r},t) \hat{D}_s(\vec{r},t)
    \hat{D}_i(\vec{r},t)
    \big) \label{eq:3}
\end{equation}
where $\vec{r} =(\vec{r}_{\perp},z)$, $\zeta_{eff}^{(2)}$ is the second-order inverse optical
susceptibility tensor
and $\vec{k}$ is the wavevector.
In addition, the indices $p,s,i $ of the displacement operator $\hat{D}$ correspond to pump, signal, and idler respectively. We can view the displacement operator $\hat{D}$ as a composition of two parts, annihilation and creation,  
\begin{equation}
    \hat{D} = \hat{D}^{+} + 
    \hat{D}^{-}
\end{equation}
where $D^{+}$ annihilates while its hermitian conjugate (h.c.) $D^{-}$ creates photons.
\begin{equation}
    \hat{D}^{+}(\vec{r},t) = i  \sum_{\vec{k}} \sqrt{\frac{\epsilon_0 n_{\vec{k} }\hbar \omega_{\vec{k}}}{2V}}  \hat{a}_{\vec{k}}(t) e^{i \vec{k} \cdot \vec{r}} \label{eq:5}
\end{equation}
with  refractive index $n_{\vec{k}}$, frequency $\omega_{\vec{k}}$ and volume of crystal $V = L_x L_y L_z$.
Photon pairs are emitted from a SPDC source of Type-0, which means that the electric field of the pump, signal, and idler light waves must be aligned parallel to the Z-axis (extraordinary axis $\vec{e}$ ) of the crystal \cite{ortega2022spatial,karan2020phase}. 

In the nonlinear Hamiltonian we only keep the terms $D^{+}_pD^{-}_sD^{-}_i$ and the hermitian conjugate $D^{-}_pD^{+}_sD^{+}_i$, since in SPDC one pump photon is annihilated to create a twin pair of signal and idler photons, or the inverse process. Although the inverse process ($h.c.$) will not play a role since we start with vacuum for signal and idler. We can now write 
\begin{equation}
    \hat{H}_{NL} = \frac{1}{3} \zeta_{eff}^{(2)} \int d^3r \big(\hat{D}^{+}_p(\vec{r},t) \hat{D}^{-}_s(\vec{r},t)\hat{D}^{-}_i(\vec{r},t) + h.c. \big)
\end{equation}

\begin{section}{Standard mode operator }
 For $\tau = \text{signal(s) or idler(i)} $, the standard mode-operator $\hat{m}_{\tau}$ annihilates a photon whose transverse wavefunction is  ${m}_{\tau}(\vec{r}_\perp)$ 
     \begin{equation}
        \hat{m}_{\tau} = \int d^2 r_{\perp} \mathcal{F}^{-1} \big \{ e^{i\Phi_{\tau}(\vec{r}_{\perp}')} C( r_{\perp}'|\sigma_c) \big \}(\vec{r}_\perp)  \hat{a}_{\tau}(\vec{r}_{\perp}) 
        \label{mhat}
    \end{equation}
    with  mode function in the crystal plane
    \begin{equation}
        {m}_{\tau}(\vec{r}_\perp)  = \mathcal{F}^{-1} \big \{ e^{i\Phi_{\tau}(\vec{r}_{\perp}')} C( r_{\perp}'|\sigma_c) \big \}(\vec{r}_\perp)
        \label{m}
    \end{equation}
    where 
    \begin{equation}
        C( r_{\perp}|\sigma_c) = Gauss(r_{\perp}|\sigma_c) =  \frac{1}{\sigma_c} \sqrt{\frac{2}{\pi}} \exp \Big(-\frac{r_{\perp}^2}{\sigma_c^2} \Big)
    \end{equation}
is the collection mode and 

\begin{equation}
    \mathcal{F}^{-1} \big \{ e^{i\Phi_{\tau}(\vec{r}_{\perp}')} C( r_{\perp}'|\sigma_c) \big \}(\vec{r}_\perp)   =  \frac{e^{ik2f}}{i\lambda f}  \int d^2r_{\perp}'e^{i\Phi_{\tau}(\vec{r}_{\perp}')} C( r_{\perp}'|\sigma_c)\, e^{\,i\frac{2\pi}{\lambda f}(\vec{r}_{\perp} \cdot \vec{r}_{\perp}')}\ 
\end{equation}
is the inverse Fourier transform of the backpropagated through the 2f system.
\end{section}

\begin{section}{Probability measurements}
\label{POVM measurements}
    The POVM operator for each arm $\tau= \text{signal(s) or idler(i)} $ is 
$\hat{\Pi}_{\tau} =  \hat{m}_{\tau} ^{\dagger} \hat{m}_{\tau}$,
    which is the photon number operator in mode ${m}_{\tau}$.
The signal/idler counts probability is
\begin{equation}
    P_{\tau} =  \bra{\Psi_{SPDC}} \hat{\Pi}_{\tau} \ket{\Psi_{SPDC}} = |C|^2 \int d^2r_{\perp} \left | \Psi(\vec{r}_{\perp}) m_{\tau}(\vec{r}_{\perp}) \right|^2
\end{equation}

For coincidence measurement we need the Joint POVM operator. The joint detection of one signal photon in mode $m_s$
  and one idler photon in mode $m_i$
  corresponds to the normally-ordered joint operator 
$\hat{\Pi}_{si} =  \hat{m}_{s} ^{\dagger} \hat{m}_{i} ^{\dagger} \hat{m}_{s} \hat{m}_{i}$.
The coincidence counts probability is 
\begin{equation}
    P_{coinc} = \bra{\Psi_{SPDC}} \hat{\Pi}_{si} \ket{\Psi_{SPDC}} = 
    |C|^2 \Big| \int  d^2r_{\perp}  \Psi(\vec{r_{\perp}}) {m}_{s}(\vec{r}_\perp) {m}_{i}(\vec{r}_\perp) \Big|^2
\end{equation}

\end{section}

\section{Coincidence to accidental ratio}
\label{CARappendix}
The coincidence to accidental ratio (CAR) is described by \cite{wang2025bright,signorini2020chip,takesue2010effects}
\begin{equation}
    CAR := \frac{\text{coincidence counts}}{\text{accidental counts}} =\frac{\langle\hat{a}_s^{\dagger} \hat{a}_i ^{\dagger} \hat{a}_s \hat{a}_i \rangle  }{\langle \hat{a}_i ^{\dagger} \hat{a}_i \rangle   \langle \hat{a}_s ^{\dagger} \hat{a}_s \rangle}
\end{equation}
The probability of coincidence counts corresponds to 
$\frac{C}{\epsilon_i \epsilon_s R}$
, where $C$ is the raw
coincidence rate, $\epsilon_{s(i)}$
is the collection efficiency of the signal (idler) channel, and $R = 5MHz $ is the pulse repetition rate. While $\langle \hat{a}_i ^{\dagger} \hat{a}_i \rangle $ and $\langle \hat{a}_s ^{\dagger} \hat{a}_s \rangle $ are the photon click probabilities at the signal
and idler ports, respectively, which equals to $\frac{S_{s(i)}}{\epsilon_{s(i)}R}
$
, where $S_{s(i)}$
is the raw single count rate. By a simple
calculation, we have $CAR = \frac{CR}{S_sS_i}
$
with the collection efficiency terms being canceled.

\section{\texorpdfstring{$\pi$ phase scan}{π phase scan}}
\label{piscan}
For the $\pi$ phase step scan we  apply the following phase patterns in the SLM. 
\begin{equation}
    \Phi_{SLM}(x,y;a) =  \begin{cases} 
      \pi & x\leq a \\
      0 & a < x 
   \end{cases}
\end{equation}
The pixel resolution of the SLM is $(H) 1920 \times (V) 1200 $ and the pixel pitch is $7.8 \mu \text{m}$.
If we upload $\Phi_{SLM}(x,y;a)$ in the signal and $\Phi_{SLM}(x,y;b)$ in the idler then 
the coincidence count probability is $P_{coinc}(a,b)$. In \cite{srivastav2022characterizing} they calculated 
\begin{equation}
    P_{coinc}(a,-a) =
\left|
N - N' \exp\left(-\frac{2a^{2}}{\sigma_{C}^{2}}\right)
\right|^{2},
\label{eq:Pr_minus} 
\end{equation}
and 
\begin{equation}
   \begin{split}
P_{coinc}(a,a) = A \Bigg[ &
\sqrt{2}\,\sigma_{P}\,
\exp\left(-2a^{2}\left(\frac{1}{\tilde{\sigma}_{P}^{2}} + \frac{1}{\sigma_{C}^{2}}\right)\right) \\
& - 2\sqrt{\pi}\,|a|\,
\exp\left(-\frac{2a^{2}}{\sigma_{C}^{2}}\right)
\mathrm{erfc}\!\left(\frac{\sqrt{2}\,|a|}{\tilde{\sigma}_{P}}\right) \\
& - \frac{\pi\sigma_{C}}{2\sqrt{2}}
\left(1 - 2\,\mathrm{erf}\!\left(\frac{\sqrt{2}\,|a|}{\sigma_{C}}\right)\right)
\Bigg]^{2},
\end{split}
\label{eq:Pr_plus}
\end{equation}
where $\tilde{\sigma}_P = \left( \frac{1}{\sigma_P^2} + \frac{1}{\sigma_C^2} \right)^{-\frac{1}{2}}$

\begin{section}{Transition probabilities}
\label{sec:transproba}
    The decomposition of the quantum Laguerre Gaussian (LG) modes in the position basis is
 \begin{equation}
     \ket{lp;w}  =\int d^2r_{\perp} LG_p^l(\vec{r}_{\perp};w) \hat{a}^{\dagger}(\vec{r}_{\perp})\ket{0} \label{eq:13}
 \end{equation}
  
 \begin{equation}
\mathrm{LG}_p^{\ell}(\rho, \phi) =
\sqrt{\frac{2\,p!}{\pi\,(p+|\ell|)!}}\,
\frac{1}{w}
\left(\frac{\rho\sqrt{2}}{w}\right)^{|\ell|}
\exp\!\left(-\frac{\rho^2}{w^2}\right)
L_p^{|\ell|}\!\left(\frac{2\rho^2}{w^2}\right)
e^{i\ell\phi},
\label{eq:LG_cylindrical}
\end{equation}
where $\rho = |\vec{r}_{\perp}|$ , \(w\) is the beam waist, \(L_p^{|\ell|}(\cdot)\) is the associated Laguerre polynomial,
 $- \infty< l < + \infty$ is the azimuthal number and $p\geq 0$ is the radial number.
We assume that we have a classical and gaussian pump.
\begin{equation}
    {D}^{+}_p(\vec{r}_{\perp},t) =  \epsilon_0 n_p^2 |E_p^0| Gauss(\vec{r}_{\perp};w_p) e^{ik_z z} \frac{e^{-i \omega_p t} }{2} \label{eq:23}
\end{equation}
where $Gauss(\vec{r}_{\perp};w_p)$ is the Gaussian beam.
We follow \cite{schneeloch2019introduction} and  derive  that

$$
 H_{NL} = \frac{\hbar |E_P^0|}{2L_z} \sum_{l_i,p_i,k_{iz}} \sum_{l_s,p_s,k_{sz}} \sqrt{\frac{\omega_i \omega_s}{n_i^2 n_s^2}} \hspace{3mm} \times$$
\begin{equation}
    \int d^3r \Big( \chi_{eff}^{(2)} Gauss(\vec{r}_{\perp};w_p)LG_{p_i}^{l_i}(\vec{r}_{\perp};w_i)LG_{p_s}^{l_s}(\vec{r}_{\perp};w_s) e^{-i\Delta_{k_z} z} e^{i \Delta \omega t} \hat{a}^{\dagger}_{l_i,p_i,k_{iz}} \hat{a}^{\dagger}_{l_s,p_s,k_{sz}} + h.c.  \Big)
\end{equation}
where $\chi^{(2)}_{eff} =  - \epsilon_0^2 n_p^2 n_i^2 n_s^2 \zeta_{eff}^{(2)}$, 
$\Delta k_z = k_{iz} + k_{sz} - k_{pz} $ and $\Delta \omega  = \omega_i + \omega_s - \omega_p$.

The transition probability to the LG modes $\mathrm{LG}_{l_i,p_i}(\omega_i)$ (idler) and $\mathrm{LG}_{l_s,p_s}(\omega_s)$ (signal), with azimuthal numbers $l_i,l_s$, radial numbers $p_i,p_s$, and frequencies $\omega_i,\omega_s$, is
$$ \Big | \bra{l_i,p_i,\omega_i;l_s,p_s,\omega_s} \ket{\Psi(t)} \Big|^2 \approx$$
$$ \left|\bra{l_i,p_i,\omega_i;l_s,p_s,\omega_s } \big(1 - \frac{i}{\hbar} \int_0^T H_{NL} dt \big) \ket{0}_i\ket{0}_s \ket{\omega_i,\omega_s} \right|^2 = $$
 \begin{equation}
     \frac{|E_p^0|^2}{4L_z^2} \chi_{eff}^{(2)} \frac{\omega_i \omega_s}{n_i^2 n_s^2} \left|\int d^2r_{\perp} Gauss(\vec{r}_{\perp};w_p)LG_{l_i}^{p_i}(\vec{r}_{\perp};w_i) LG_{l_s}^{p_s}(\vec{r}_{\perp};w_s) \right| ^2 \left| \int_0^T dt e^{i\Delta \omega t } \right| ^2 \label{transitionprob}
 \end{equation}
 where $T = \frac{L_z}{\frac{c}{n_p}}$ is the time the beam has spent inside the non-linear crystal.
Now we can decompose the 
SPDC state  into LG modes
\begin{equation}
    \ket{\Psi_{SPDC}} \propto \sum_{l_s,p_s} \sum_{l_i,p_i} C_{p_s,p_i}^{l_s,l_i} \ket{l_s,p_s ; l_i,p_i}  
\end{equation}
where \begin{equation}
    C_{p_s,p_i}^{l_s,l_i} = \bra{l_i,p_i,\omega_i;l_s,p_s,\omega_s} \ket{\Psi_{SPDC}(t)} 
\end{equation}
Since the pump is Gaussian we know that $l_p = 0$, and from the conservation of OAM this means that $l=l_s =- l_i$.
 If we further assume that $p_i = p_s = 0$, we find that
\begin{equation}
    \ket{\Psi_{SPDC}} = C_1 \sum_{l=-\infty} ^{+\infty} C_{0,0}^{l,-l} \ket{l,0,\omega_s}_s \ket{-l,0,\omega_i}_i
\end{equation}
with
 $C_1 = \left( \frac{|E_p^p|^2}{4L_z} \chi_{eff}^{(2)} \frac{\omega_i \omega_s}{n_i^2 n_s^2} T^2 
    \right)^{1/2}  $
    and 
as was derived in \cite{yao2011angular}
\begin{equation}
    C_{0,0}^{l,-l} = \sqrt{\frac{2}{w_p^2 \pi}} \big(\frac{2\gamma_i \gamma_s}{1+2\gamma_s \gamma_s} \big)^{|l|+1} =\sqrt{\frac{2}{w_p^2 \pi}} \big(\frac{2\gamma^2}{1+2\gamma^2} \big)^{|l|+1}
\end{equation}

\end{section}

\begin{section}{SLM holograms}

The hologram that we project onto the signal or idler SLM is characterized by the phase $exp(i \Phi_{\tau}^{(SLM)})$, where $\tau = \text{signal(s) or idler(i)} $.
The field we want to create is
\begin{equation}
    \psi_{\tau}(\vec{r}_{\perp}) = a_{\tau}(\vec{r}_{\perp}) exp(i\phi_{\tau}(\vec{r}_{\perp}))
\end{equation}
where $a_{\tau}(\vec{r}_{\perp})\geq 0$ is the amplitude and $0\leq \phi_{\tau}(\vec{r}_{\perp}) < 2\pi$ is the phase.
The hologram that we imprint on the SLM is based on the Lee holography formula \cite{ando2008mode,arrizon2007pixelated,bolduc2013exact,forbes2016creation,pinnell2020modal}
\begin{equation}
    \Phi^{(SLM)}_\tau (\vec{r}_{\perp}) = \mod(  \phi_{\tau}(\vec{r}_{\perp})  -\pi F_{\tau}(\vec{r}_{\perp})    + \mod(2\pi ( xg_{x,\tau}+yg_{y,\tau} ),2\pi  ),2\pi) 
\end{equation}
where 
\begin{equation}
    F_{\tau}(\vec{r}_{\perp}) = 1 + sinc^{-1} \Big( \frac{a_{\tau}(\vec{r}_{\perp})}{\max_{\vec{r}_{\perp}} a_{\tau}(\vec{r}_{\perp})} \Big)
\end{equation}
\end{section}

\section{Additional Distance Matrices}
\begin{figure}[htbp]  
    \centering

    \begin{minipage}{0.31\textwidth}
        \centering
        \begin{tikzpicture}
            \node[anchor=south west, inner sep=0] (image) at (0,0) {\includegraphics[width=4.1cm,height=4cm]{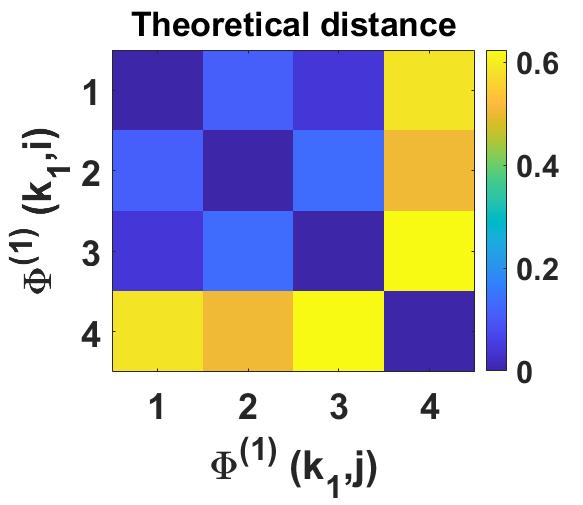}};
            \node[anchor=north west, xshift=-4pt, yshift=2pt] at (image.north west) {\textbf{(a)}};
        \end{tikzpicture}
    \end{minipage}\hfill
    \begin{minipage}{0.31\textwidth}
        \centering
        \begin{tikzpicture}
            \node[anchor=south west, inner sep=0] (image) at (0,0) {\includegraphics[width=4.1cm,height=4cm]{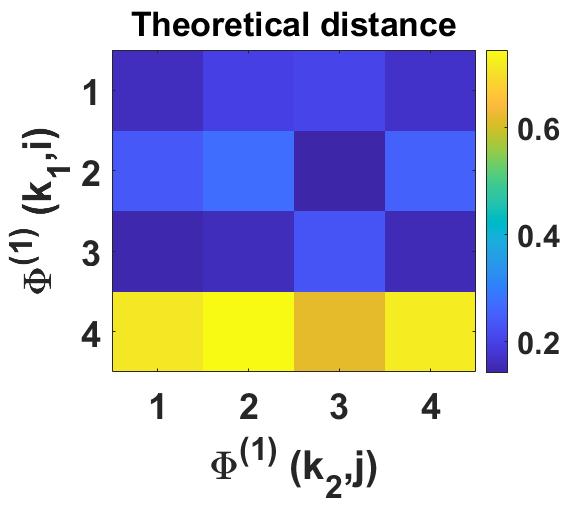}};
            \node[anchor=north west, xshift=-4pt, yshift=2pt] at (image.north west) {\textbf{(b)}};
        \end{tikzpicture}
    \end{minipage}\hfill
    \begin{minipage}{0.31\textwidth}
        \centering
        \begin{tikzpicture}
            \node[anchor=south west, inner sep=0] (image) at (0,0) {\includegraphics[width=4.1cm,height=4cm]{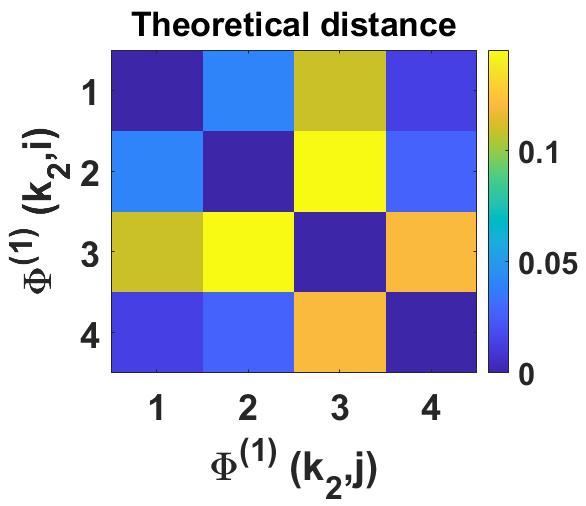}};
            \node[anchor=north west, xshift=-4pt, yshift=2pt] at (image.north west) {\textbf{(c)}};
        \end{tikzpicture}
    \end{minipage}

    \vspace{0.3cm}

    \begin{minipage}{0.31\textwidth}
        \centering
        \begin{tikzpicture}
            \node[anchor=south west, inner sep=0] (image) at (0,0) {\includegraphics[width=4.1cm,height=4cm]{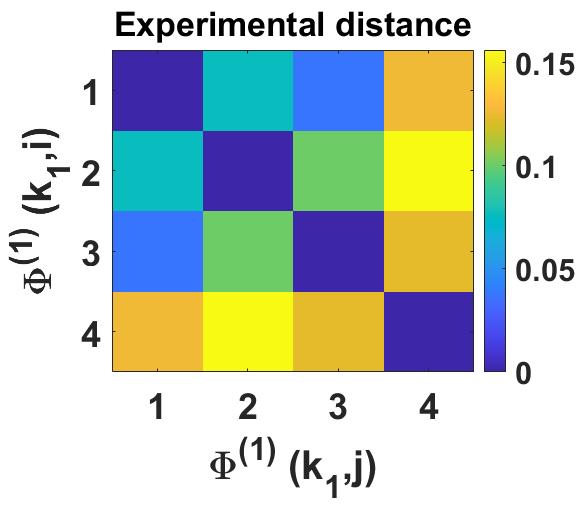}};
            \node[anchor=north west, xshift=-4pt, yshift=2pt] at (image.north west) {\textbf{(d)}};
        \end{tikzpicture}
    \end{minipage}\hfill
    \begin{minipage}{0.31\textwidth}
        \centering
        \begin{tikzpicture}
            \node[anchor=south west, inner sep=0] (image) at (0,0) {\includegraphics[width=4.1cm,height=4cm]{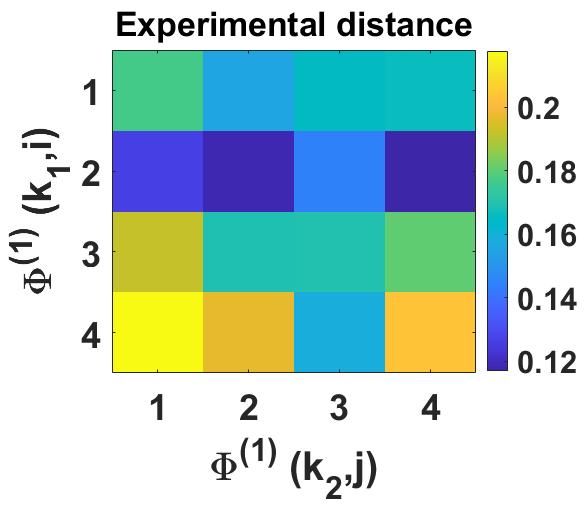}};
            \node[anchor=north west, xshift=-4pt, yshift=2pt] at (image.north west) {\textbf{(e)}};
        \end{tikzpicture}
    \end{minipage}\hfill
    \begin{minipage}{0.31\textwidth}
        \centering
        \begin{tikzpicture}
            \node[anchor=south west, inner sep=0] (image) at (0,0) {\includegraphics[width=4.1cm,height=4cm]{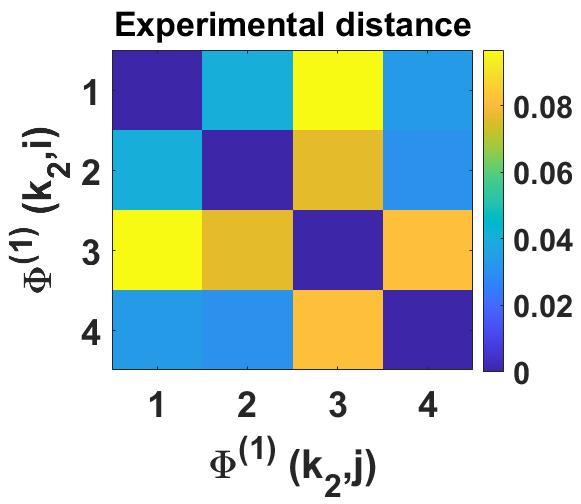}};
            \node[anchor=north west, xshift=-4pt, yshift=2pt] at (image.north west) {\textbf{(f)}};
        \end{tikzpicture}
    \end{minipage}

    \caption{\textbf{Comparison between theory and experiment: } Theoretical and experimental distance between the $J=4$ perturbed modes for $\delta = \frac{\pi}{30}$. The top row shows the theoretical predictions (a-c) and the bottom row shows the experimental results (d-f).}
    \label{fig:piover30}
\end{figure}

\begin{figure}[htbp]  
    \centering

    \begin{minipage}{0.31\textwidth}
        \centering
        \begin{tikzpicture}
            \node[anchor=south west, inner sep=0] (image) at (0,0) {\includegraphics[width=4.1cm,height=4cm]{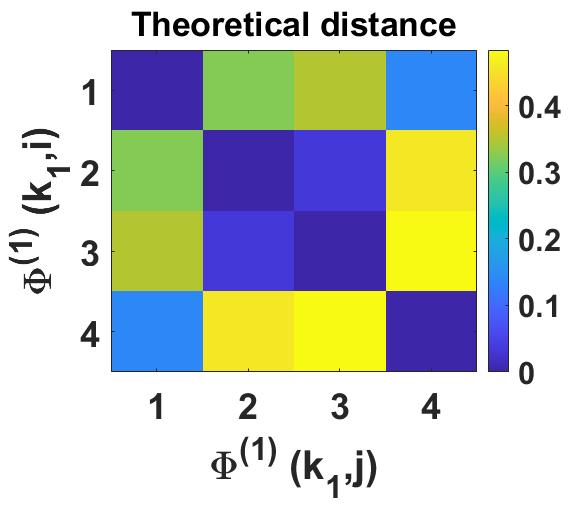}};
            \node[anchor=north west, xshift=-4pt, yshift=2pt] at (image.north west) {\textbf{(a)}};
        \end{tikzpicture}
    \end{minipage}\hfill
    \begin{minipage}{0.31\textwidth}
        \centering
        \begin{tikzpicture}
            \node[anchor=south west, inner sep=0] (image) at (0,0) {\includegraphics[width=4.1cm,height=4cm]{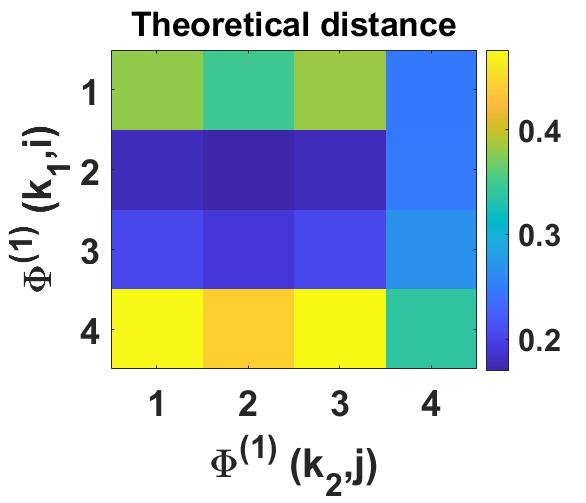}};
            \node[anchor=north west, xshift=-4pt, yshift=2pt] at (image.north west) {\textbf{(b)}};
        \end{tikzpicture}
    \end{minipage}\hfill
    \begin{minipage}{0.31\textwidth}
        \centering
        \begin{tikzpicture}
            \node[anchor=south west, inner sep=0] (image) at (0,0) {\includegraphics[width=4.1cm,height=4cm]{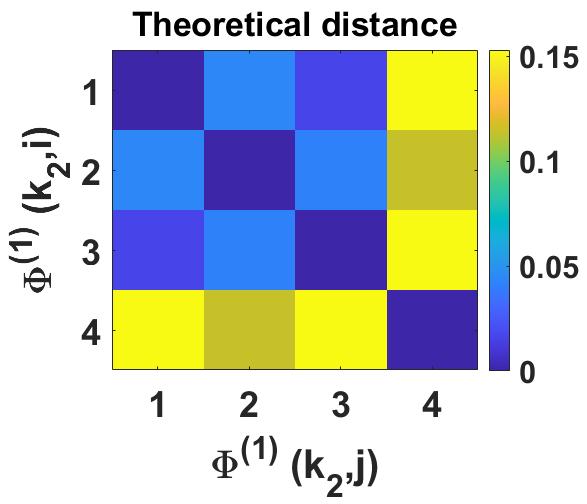}};
            \node[anchor=north west, xshift=-4pt, yshift=2pt] at (image.north west) {\textbf{(c)}};
        \end{tikzpicture}
    \end{minipage}

    \vspace{0.3cm}

    \begin{minipage}{0.31\textwidth}
        \centering
        \begin{tikzpicture}
            \node[anchor=south west, inner sep=0] (image) at (0,0) {\includegraphics[width=4.1cm,height=4cm]{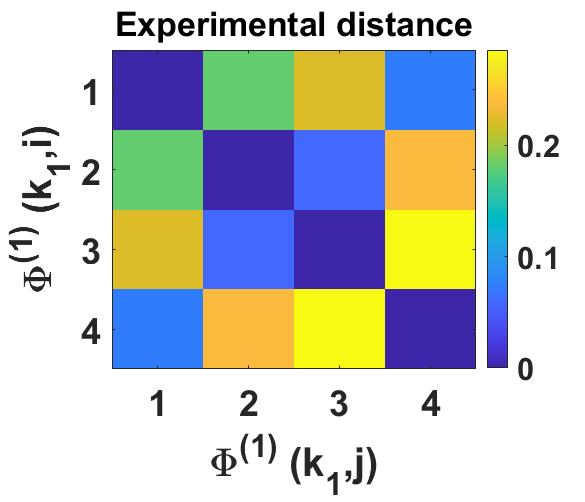}};
            \node[anchor=north west, xshift=-4pt, yshift=2pt] at (image.north west) {\textbf{(d)}};
        \end{tikzpicture}
    \end{minipage}\hfill
    \begin{minipage}{0.31\textwidth}
        \centering
        \begin{tikzpicture}
            \node[anchor=south west, inner sep=0] (image) at (0,0) {\includegraphics[width=4.1cm,height=4cm]{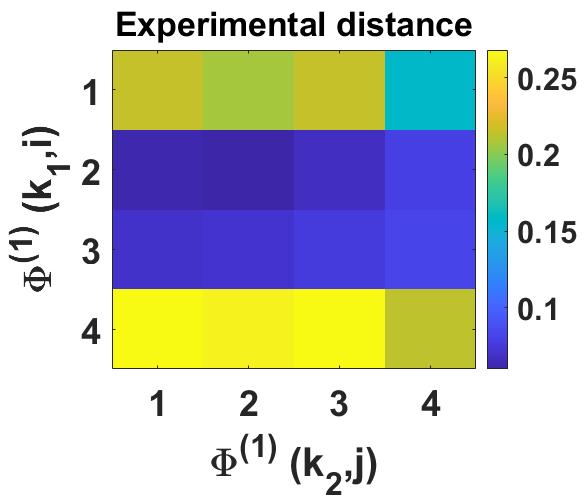}};
            \node[anchor=north west, xshift=-4pt, yshift=2pt] at (image.north west) {\textbf{(e)}};
        \end{tikzpicture}
    \end{minipage}\hfill
    \begin{minipage}{0.31\textwidth}
        \centering
        \begin{tikzpicture}
            \node[anchor=south west, inner sep=0] (image) at (0,0) {\includegraphics[width=4.1cm,height=4cm]{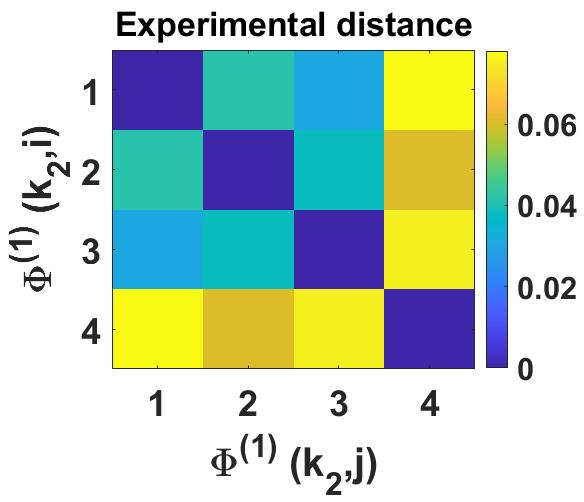}};
            \node[anchor=north west, xshift=-4pt, yshift=2pt] at (image.north west) {\textbf{(f)}};
        \end{tikzpicture}
    \end{minipage}

    \caption{\textbf{Comparison between theory and experiment: } Theoretical and experimental distance between the $J=4$ perturbed modes for $\delta = \frac{\pi}{20}$. The top row shows the theoretical predictions (a-c) and the bottom row shows the experimental results (d-f).}
    \label{fig:piover20}
\end{figure}

In the main text, we discussed the two limiting perturbation regimes, $\delta = \pi/40$ and $\delta = \pi/10$. For completeness, we report here the distance matrices for the two intermediate thresholds, $\delta = \pi/30$ and $\delta = \pi/20$. The matrices for $\delta = \pi/30$ and $\delta = \pi/20$ shown in Figs.~\ref{fig:piover30} and \ref{fig:piover20}, respectively, are consistent with the behavior observed at the other perturbation levels and confirm that the horizontal line associated with mode $i_{\max}$ is also present.

\newpage
\section{Estimating  the noise floor}
\label{sec:noise_exp}
We compare the fitted offset to an independent experimental estimate obtained from repeated measurements of the same mode pair.
The experimental noise floor is estimated from the independent realizations of each mode. For \(k_1\) we have three realizations and for \(k_2\) two realizations, which we label as \(\alpha \in \{k_1^{(1)},k_1^{(2)},k_1^{(3)} \}\) for the three realizations of mode $k_1$ and \(\beta = \{k_2^{(1)},k_2^{(2)} \} \) for the two realizations of mode $k_2$. Since any two realizations of the \emph{same} mode are measurements of the same physical pattern, the true distance between them is zero, and any measured distance is pure noise. This is the basis of the same-mode noise estimate.

 For each independent pair of realizations, \(\alpha \)  and \(\beta \), we compute the same \(J \times J\) matrix \(E^{(\alpha,\beta)}\),
 \begin{equation}
    E^{(\alpha,\beta)}_{ij} = \frac{1}{K}\sum_{m =1}^K
    \Big| \widetilde{\mathrm{CAR}}_{\alpha,i}(m) - \widetilde{\mathrm{CAR}}_{\beta,j}(m) \Big|,
    \label{eq:E_ab}
\end{equation}
 with $K=K_{max} = 100$
 and compare it to the theoretical matrix \(T^{(k_1, k_2)}\) using the scaled-Frobenius error
\begin{equation}
    \varepsilon^{(\alpha,\beta)}_{\mathrm{F}}(k_1,k_2)
    = \frac{\|T^{(k_1, k_2)} - s^{(\alpha,\beta)} E^{(\alpha,\beta)}\|_F}{\|T^{(k_1, k_2)}\|_F},
    \qquad
    s^{(\alpha,\beta)} = \frac{\langle T^{(k_1, k_2)}, E^{(\alpha,\beta)}\rangle_F}{\langle E^{(\alpha,\beta)}, E^{(\alpha,\beta)}\rangle_F}.
    \label{eq:eps_cross}
\end{equation}
The optimal scale \(s^{(\alpha,\beta)}\) removes any constant multiplicative offset between theory and experiment, so \(\varepsilon^{(\alpha,\beta)}_{\mathrm{F}}(k_1,k_2)\) measures the shape mismatch only. Across the pairs $(\alpha,\beta) \in \{ (k_1^{(m)},k_2^{(n)}): 1\leq m \leq 3  \text{ and } 1 \leq n \leq 2 \}$
realization pairs, the spread (standard deviation) of \(\varepsilon^{(\alpha,\beta)}_{\mathrm{F}}(k_1,k_2)\) is the experimental noise floor in the same metric as the JL fit:

\begin{equation}
\sqrt{b_{\mathrm{exp}}}^{(k_1, k_2)}
    = \mathrm{std}\!\left(\big\{ \varepsilon^{(\alpha,\beta)}_{\mathrm{F}}(k_1,k_2) \big\}_{\alpha,\beta}\right)
\end{equation}
Similarly, we can define across pairs $(\alpha,\alpha') \in \{ (k_1^{(m)},k_1^{(m')}): 1 \leq m \leq m' \leq 3 \}$

\begin{equation}
    \sqrt{b_{\mathrm{exp}}}^{(k_1, k_1)}
    = \mathrm{std}\!\left(\big\{ \varepsilon^{(\alpha,\alpha')}_{\mathrm{F}}(k_1,k_1) \big\}_{\alpha,\alpha'}\right)
\end{equation}
and across pairs $(\beta,\beta') \in \{ (k_2^{(n)},k_2^{(n')}): 1 \leq n \leq n'\leq 2  \}$
    \begin{equation}
        \sqrt{b_{\mathrm{exp}}}^{(k_2, k_2)}
    = \mathrm{std}\!\left(\big\{ \varepsilon^{(\beta,\beta')}_{\mathrm{F}}(k_2,k_2) \big\}_{\beta,\beta'}\right)
    \end{equation}

\begin{figure}[htbp]  
    \centering

    \begin{minipage}{0.48\textwidth}
        \centering
        \begin{tikzpicture}
            \node[anchor=south west, inner sep=0] (image) at (0,0) {\includegraphics[width=6.3cm,height=6.2cm]{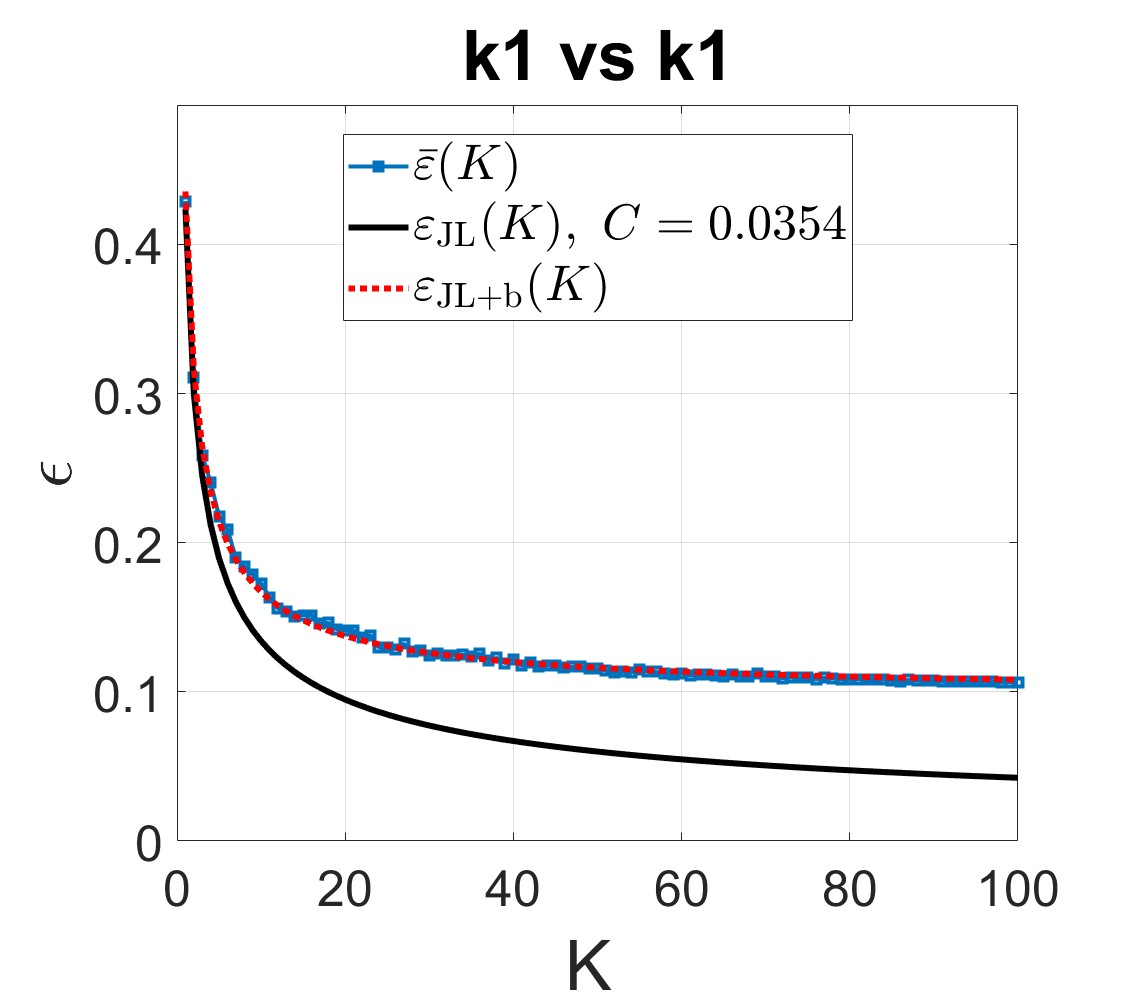}};
            \node[anchor=north west, xshift=-4pt, yshift=2pt] at (image.north west) {\textbf{(a)}};
        \end{tikzpicture}
    \end{minipage}\hfill
    \begin{minipage}{0.48\textwidth}
        \centering
        \begin{tikzpicture}
            \node[anchor=south west, inner sep=0] (image) at (0,0) {\includegraphics[width=6.3cm,height=6.2cm]{{k1_vs_k2__new_}.jpg}};
            \node[anchor=north west, xshift=-4pt, yshift=2pt] at (image.north west) {\textbf{(b)}};
        \end{tikzpicture}
    \end{minipage}

    \vspace{0.3cm}

    \hspace*{-2cm}
    \begin{minipage}{0.31\textwidth}
        \centering
        \begin{tikzpicture}
            \node[anchor=south west, inner sep=0] (image) at (0,0) {\includegraphics[width=6.4cm,height=6.2cm]{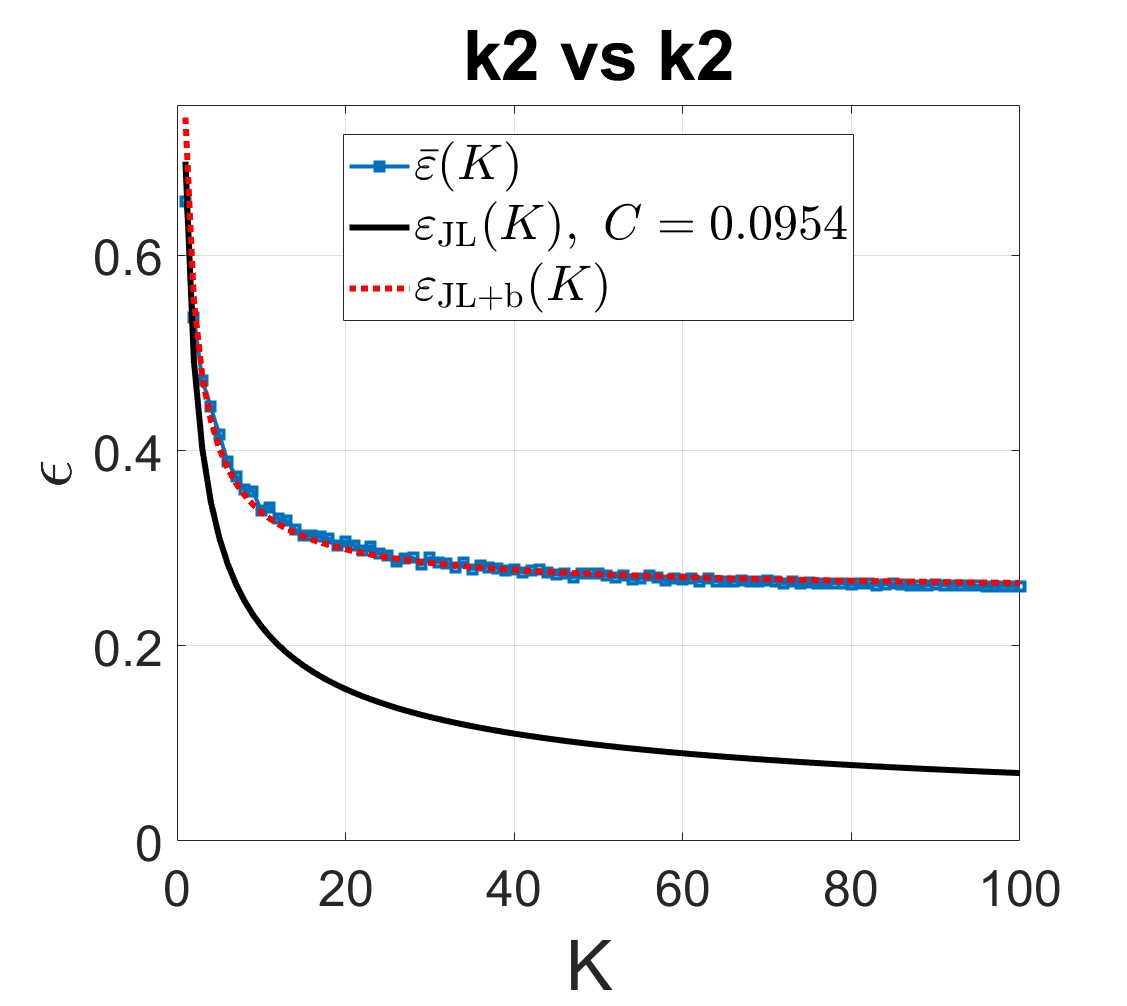}};
            \node[anchor=north west, xshift=-4pt, yshift=2pt] at (image.north west) {\textbf{(c)}};
        \end{tikzpicture}
    \end{minipage}

    \vspace{0.3cm}

    \caption{\textbf{Experimental noise floor.} Scaled-Frobenius errors for a realization between modes $k_1=k_1^{(1)}, k_2 = k_2^{(1)}$ for same-mode: (a),(c); cross-mode: (b). Notice that for $K \to \infty$ the plotted error converges to $\sqrt{b_{\mathrm{fit}}}$.}
    \label{Error modes}
\end{figure}

This choice is deliberate. The scaled-Frobenius metric of Eq.~\eqref{eq:eps_cross} is exactly the metric minimized by the JL fit, so the experimental spread is directly comparable to the fitted offset \(\sqrt{b_{\mathrm{fit}}}\). For the case $k_1 $ - $k_2$, we find that the fitted noise offset  $\sqrt{b_{\mathrm{fit}}} = 0.17$ and the experimental noise offset  $\sqrt{b_{\mathrm{exp}}} = 0.155$ are in close agreement. For the case $k_2 $ - $k_2$, we find that the fitted noise offset  $\sqrt{b_{\mathrm{fit}}} = 0.2549$ and the experimental noise offset  $\sqrt{b_{\mathrm{exp}}} = 0.2514$ are in close agreement. 
 For the case $k_1 $ - $k_1$, we find that the fitted noise offset  $\sqrt{b_{\mathrm{fit}}} = 0.0995$ and the experimental noise offset  $\sqrt{b_{\mathrm{exp}}} =0.1928 $ 
 are not so close.
In Fig. \ref{Error modes} we plot the experimental and theoretical cross-mode error (Fig. \ref{Error modes} (b)) and   same-mode error (Fig. \ref{Error modes} (a),(c)) for one realization between modes $ k_1=k_1^{(1)}, k_2 = k_2^{(1)}$.

 \newpage

\bibliographystyle{abbrv}
\bibliography{References}

\end{document}